\documentclass{aa}  

\usepackage{graphicx}
\usepackage{txfonts}
\usepackage{lipsum}
\usepackage{siunitx}
\usepackage{subcaption}         
\usepackage{lscape}             
\usepackage{placeins}           
\usepackage{xcolor}                           
\DeclareRobustCommand{\added}[1]{{\color{blue}#1}}
\DeclareRobustCommand{\removed}[1]{{\color{red}#1}}
\DeclareRobustCommand{\replaced}[2]{{\color{red}#1} {\color{blue}#2}}
\renewcommand{\added}[1]{#1}
\renewcommand{\removed}[1]{}
\renewcommand{\replaced}[2]{#2}

\begin{document}

   \title{Effective temperature prediction for Gaia eclipsing binaries using ensemble of random forest models}

   \subtitle{}

%

   \author{M. Gabdeev\inst{1}\fnmsep\thanks{Corresponding author: maksim.gabdeev@upjs.sk}
        \and Š. Parimucha\inst{1}
        }

   \institute{Institute of Physics, Faculty of Science, Pavol Jozef \v{S}af\'arik University in Ko\v{s}ice, 040 01, Ko\v{s}ice, Slovakia}

   \date{Received September 30, 20XX}

\titlerunning{Gaia EB temperatures determined using ensemble of RF models}
\authorrunning{M. Gabdeev \& Š. Parimucha}

\abstract
  {Eclipsing binaries (EBs) are essential benchmarks for stellar physics,
  providing precise measurements of stellar masses and radii while serving as
  vital indicators for the cosmic distance scale.}
  {Despite the wealth of data in Gaia Data Release 3, approximately
  894\,000 of the 2.17 million identified EBs lack effective
  temperature ($T_{\rm eff}$) estimates.  This work aims to bridge this gap by
  developing a robust machine learning framework to predict expected General Stellar Parametriser from Photometry (GSP-Phot) $T_{\rm eff}$
  using exclusively Gaia DR3 photometry and EB catalogue quantities,
  deliberately excluding parallax to ensure the independence of subsequent
  absolute scaling.}
  {We trained four complementary random forest (RF) models on GSP-Phot temperatures: a base model using Gaia
  magnitudes, colours, extinction, and orbital frequency; a model restricted
  to quality flagged GSP-Phot labels; a model augmented with unsupervised
  K-means memberships of the feature space; and a model incorporating
  light curve morphology parameters from the EB catalogue.  The four members
  are combined by a probabilistic selector that maps each star into a shared
  principal component plane and weights the models by kernel density
  estimates of their local good/bad error behaviour, while assigning spatial coverage and reliability flags to every prediction.}
  {The resulting catalogue provides new expected GSP-Phot $T_{\rm eff}$ values for 847\,486 EBs
  without GSP-Phot estimates. \added{A leakage free sample, which was heavily dominated by low-quality GSP-phot targets, was created to implement the selector. Despite this on that} sample the
  ensemble reaches a median absolute error of \replaced{\SI{311}{K}}{\SI{305}{K}}, with \replaced{68.6\%}{69.0\%} of
  predictions within 10\% relative error of the reference label, and every prediction is
  released with reliability flags.  While predictions for cooler stars ($T_{\rm eff} < \SI{7500}{K}$) are robust, catalogue predictions for hot stars ($T_{\rm eff} > \SI{9000}{K}$) carry low reliability due to optical photometric degeneracy and sparse training coverage, and should be treated with caution. Combined with
  existing GSP-Phot measurements, our framework achieves 97.9\% $T_{\rm eff}$
  coverage of the Gaia EB population.}
  {These temperatures provide the community with priors necessary
  to fix the radiative scale in light curve modelling pipelines, such as
  ELISa, facilitating the determination of absolute stellar parameters.}


   \maketitle
\nolinenumbers

\section{Introduction}
Eclipsing binaries (EBs) serve as fundamental pillars of modern astrophysics, providing one of the few direct methods for measuring stellar masses and radii with high precision \citep{Andersen1991, Torres2010}. EBs became distance indicators and stringent tests for stellar evolution models, their accurate characterisation is essential for calibrating the cosmic distance scale and understanding stellar structure. With the publication of the EBs catalogue as part of \replaced{Gaia DR3}{Gaia Data Release 3} (Gaia EB) \citep{GaiaDR3_EB}, the astronomical community now has access to a list of more than 2 million objects classified as EBs, marking roughly a tenfold increase compared to earlier catalogues.

Traditionally, the precise determination of stellar parameters for EBs relies on the combined analysis of multi-band photometric light curves and spectroscopic measurements. The modelling of light curves restricts the geometric configuration of the system --- orbital inclination, fractional radii, and its effective temperature ratios, while radial velocities from spectroscopic measurements establish the absolute scale of the system --- component masses, radii, luminosities, and the distance between components. The effective temperatures of the individual components are usually determined by either spectroscopic analysis of the composite spectrum or by photometric colour indices calibrated against singular stars. 

Several sophisticated codes have been developed to facilitate the modelling process of EBs, such as Wilson-Devinney code \citep{Wilson1971}, JKTEBOP \citep{Southworth2008}, PHOEBE \citep{Prsa2005, Prsa2016} and ELISa \citep{Cokina2021}. The Temperatures for Eclipsing Binaries (TEB) code determines effective temperatures by modelling the spectral energy distribution of EBs \citep{Miller2020}.
Whilst the codes provide the rigorous physical frameworks necessary for high precision modelling, they are primarily designed for the analysis of well sampled light curves where reasonable initial parameters are already established. Their application to large scale surveys is frequently limited by a lack of automated preprocessing and the computational 'initial value' problem. Without accurate starting estimates, these codes struggle to navigate the complex, degenerate parameter spaces inherent in sparse or noisy data. Consequently, a significant methodological gap remains between the rapid classification required for survey pipelines and the intensive, human guided synthesis offered by traditional modelling suites. 

Nevertheless, the General Stellar Parametriser from Photometry (GSP-Phot) project \citep{GSPphot} provides $T_{\rm eff}$,
$\log g$, and [Fe/H] for more than 400 million objects. \citet{Avdeeva2024} validated the GSP-phot catalogue temperatures against the
high resolution spectroscopic surveys APOGEE \citep{Majewski2017} and
GALAH \citep{Buder2025}, showing that more than 60\% of entries have
temperature estimates consistent with spectroscopic precision. However, the GSP-Phot pipeline suffers from known systematic biases, including a strong temperature--extinction ($T_{\rm eff}$--$A_0$) degeneracy in low-resolution BP/RP spectra and systematic underestimation for hot stars \citep{GSPphot, Avdeeva2024}. Consequently, models trained on these labels do not recover an unbiased physical ground truth, but rather predict the expected GSP-Phot $T_{\rm eff}$ value for objects lacking a pipeline solution. For unresolved binary systems,
Gaia also offers temperatures from the Multiple star classifier
(MSC), which is explicitly trained to treat composite spectra \citep{Creevey2023}. We
cross-matched the Gaia eclipsing binary catalogue with both
GSP-phot and MSC products and analysed both samples to adopt one as our primary training labels (Sect.~\ref{sec:label_selection}). As a result we got a final sample an order of magnitude larger than spectroscopic training sets available for stars of all types.

The exponential growth of data from surveys establishes machine learning (ML) as a fundamental tool for stellar parameter estimation \citep{Li2025}. \replaced{RF}{Random forest (RF)} models, in particular, have proven effective for this task. For instance, \citet{Bai2019} applies this algorithm to derive effective temperatures for over 100 million stars in Gaia DR2. However, unlike their approach, which incorporates astrometric parameters parallax and proper motion ($\varpi, \mu$) to break the degeneracy between temperature and extinction, our pipeline excludes these values to maintain independence from geometric distance constraints. Alternative architectures have also been explored. \citet{Tarantino2025} use Gaia-ESO survey \citep{Gilmore2012, Randich2013} and Gaia DR3 \citep{GaiaDR3_main} and 2MASS \citep{Skrutskie2006} photometry to train neural networks
capable of predicting precise effective temperatures for young stars, achieving
performance comparable to spectroscopy. \citet{Wang2022} utilises 12-band J-PLUS \citep{Cenarro2019} photometry as features to train support vector regression models against labels from LAMOST \citep{Luo2015}, APOGEE, and SEGUE \citep{Yanny2009}.

This work is a part of the project to develop a robust automated pipeline for estimating stellar parameters for EBs using photometry. 
For that we created a synthetic dataset using ELISa code to train deep learning models to predict parameters. 
We already published the results of the first step in the pipeline: classification of EBs using computer vision techniques \citep{Parimucha2025}.
The paper contains the details of the classification algorithm and the synthetic dataset. 
We also train deep learning models to predict EB system parameters using Gaia DR3 light curves including ratio of effective temperatures of the primary star ($T_1$)  to the secondary star ($T_2$) in a system $T_1/T_2$. 
To calculate absolute values of effective temperatures we need to estimate the temperature for one of the components. 

This paper is organised as follows: in Sect.~\ref{sec:data} we describe the
selection of the training labels and the preparation of the
photometric, extinction, and eclipsing-binary features used to train and
test the models.
In Sect.~\ref{sec:four_models} we introduce the four random forest
models, and in Sect.~\ref{sec:optimisation} we describe their
hyperparameter optimisation and validation on a leakage free common sample.
In Sect.~\ref{sec:pca_kde} we present the principal component analysis and kernel density estimation (PCA--KDE) selector that combines
the four models into the deployed soft ensemble and assigns spatial reliability flags to each prediction.
In Sect.~\ref{sec:results} we present the resulting temperature catalogue
and its accuracy flags, and in Sect.~\ref{sec:conclusions} we discuss the
results and future work.



    


\section{Data preparation}
\label{sec:data}

The following section \added{describes a series of experiments} conducted to optimise the temperature estimation pipeline. 
It is necessary to mention that we deliberately excluded parallax measurements from our feature set. 
While parallaxes could provide luminosity constraints, their uncertainties increase significantly for distant fainter objects --- the population we aim to characterise. 
Furthermore, avoiding parallax usage at the prediction stage prevents circularity in subsequent analyses. 
The primary effective temperature derived here will be used in conjunction with temperature ratios ($T_1/T_2$), inclinations, and potentials derived from light curve modelling using ELISa to fix the scale of the binary system. 
Subsequent integration with Gaia parallaxes allows determination of absolute luminosities and radii, which can ultimately constrain masses via mass-luminosity relations for main sequence components. 
Using parallax to predict $T_{1}$ would compromise the independence of this absolute scaling step. \added{We note that the GSP-Phot pipeline itself uses the Gaia parallax as an input when deriving its astrophysical parameters \citep{GSPphot}, so the training labels already contain population-level astrometric information. However, because our predictions do not use the parallax of each individual object as an input feature, per-object independence from the target's measured parallax is preserved.} 

\subsection{Selection of training effective temperatures}
\label{sec:label_selection}

When selecting the most appropriate effective temperature ($T_{\rm eff}$)
estimates from the Gaia pipeline to train our ML
models, the MSC module initially appears as the
most suitable candidate, given its specific design for unresolved binary
systems.  We tested MSC estimates against the GSP-phot to choose the training labels for our models in three steps: catalogue coverage based on number of objects, based on temperature range, and validation on catalogued 
detached and overcontact systems.

Table \ref{tab:gsp_coverage} compares the availability of GSP-phot and MSC
temperatures for Gaia EB objects
($N = 2\,169\,721$).
GSP-phot provides valid $T_{\rm eff}$ for $1.28\times10^{6}$ objects
(58.8\%), whereas MSC yields only $1.07\times10^{6}$ solutions (49.5\%).
An additional $3.67\times10^{5}$ objects have GSP-phot but no MSC estimate, whereas the reverse case, MSC without
GSP-phot, affects only 7.6\% of sources. 
GSP-phot therefore offers substantially broader coverage of
the catalogue and is preferred on quantitative grounds.

\begin{table}
\caption{Coverage of GSP-phot and MSC effective temperatures in the Gaia
EB catalogue.}
\label{tab:gsp_coverage}
\centering
\begin{tabular}{lrcc}
\hline
\hline
Product & $N_{\mathrm{valid}}$ & Fraction [\%] & $N_{\mathrm{missing}}$ \\
\hline
GSP-phot 
  & 1\,276\,166 & 58.8 & 893\,555 \\
MSC 
  & 1\,074\,092 & 49.5 & 1\,095\,629 \\
GSP-phot only 
  & 366\,709 & 16.9 & --- \\
MSC only 
  & 164\,635 & 7.6 & --- \\
\hline
\end{tabular}
\end{table}

\begin{figure*}
\centering
\includegraphics[width=\linewidth]{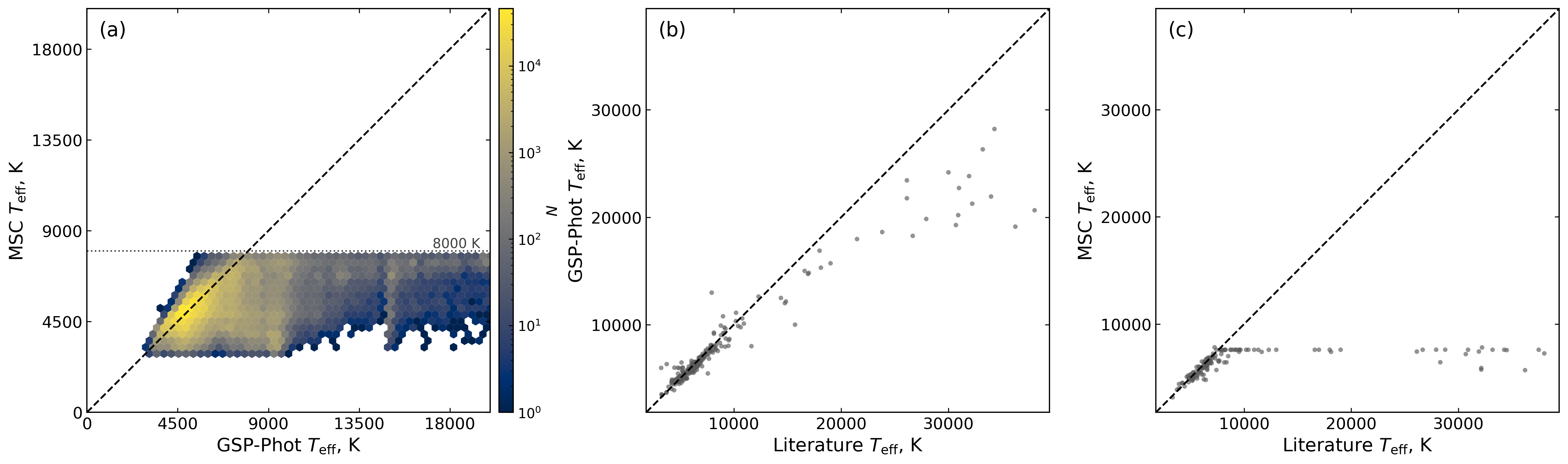}
\caption{Validation on detached systems.
(a) GSP-phot versus MSC, dotted line:
MARCS ceiling at \SI{8000}{K}.
(b) DEBCat literature $T_{\rm eff}$ versus uncorrected GSP-phot. (c) DEBCat literature $T_{\rm eff}$ versus MSC
}
\label{fig:label_detached}
\end{figure*}


The MSC pipeline relies on the MARCS stellar atmosphere library~\citep{Gustafsson2008}, which imposes
a theoretical upper boundary of \SI{8000}{K}.  In our catalogue, MSC
temperatures never exceed \SI{7997}{K}.  Fig.~\ref{fig:label_detached}
compares GSP-phot and MSC across the full joint sample and against literature
temperatures from the detached eclipsing binary catalogue (DEBCat)
\citep{DEBCat}.

Panel~(a) shows GSP-phot versus MSC: MSC values pile up below the MARCS ceiling while GSP-phot extends to much higher
temperatures.  Panel~(b) compares uncorrected GSP-phot with DEBCat primary
temperatures ($N = 246$, mean absolute error (MAE) of \SI{1058}{K},
75\% within 10\%, \replaced{$r = 0.97$}{coefficient of determination $R^{2} = 0.93$ }; definitions of all point estimate diagnostics are provided in Appendix~\ref{app:point_metrics}).  Although a systematic bias appears for
$T_{\rm eff} > \SI{10000}{K}$ (median offset $-3508$\,K for the 35 hottest
systems), GSP-phot tracks the full detached sequence.  Panel~(c) shows the
same DEBCat comparison for MSC ($N = 97$): hot detached primaries are truncated near \SI{8000}{K}, making MSC
unsuitable for the hot tail of our sample.  GSP-phot is therefore the more
appropriate label source for the full temperature range spanned by eclipsing
binaries.

\begin{figure*}
\centering
\includegraphics[width=\linewidth]{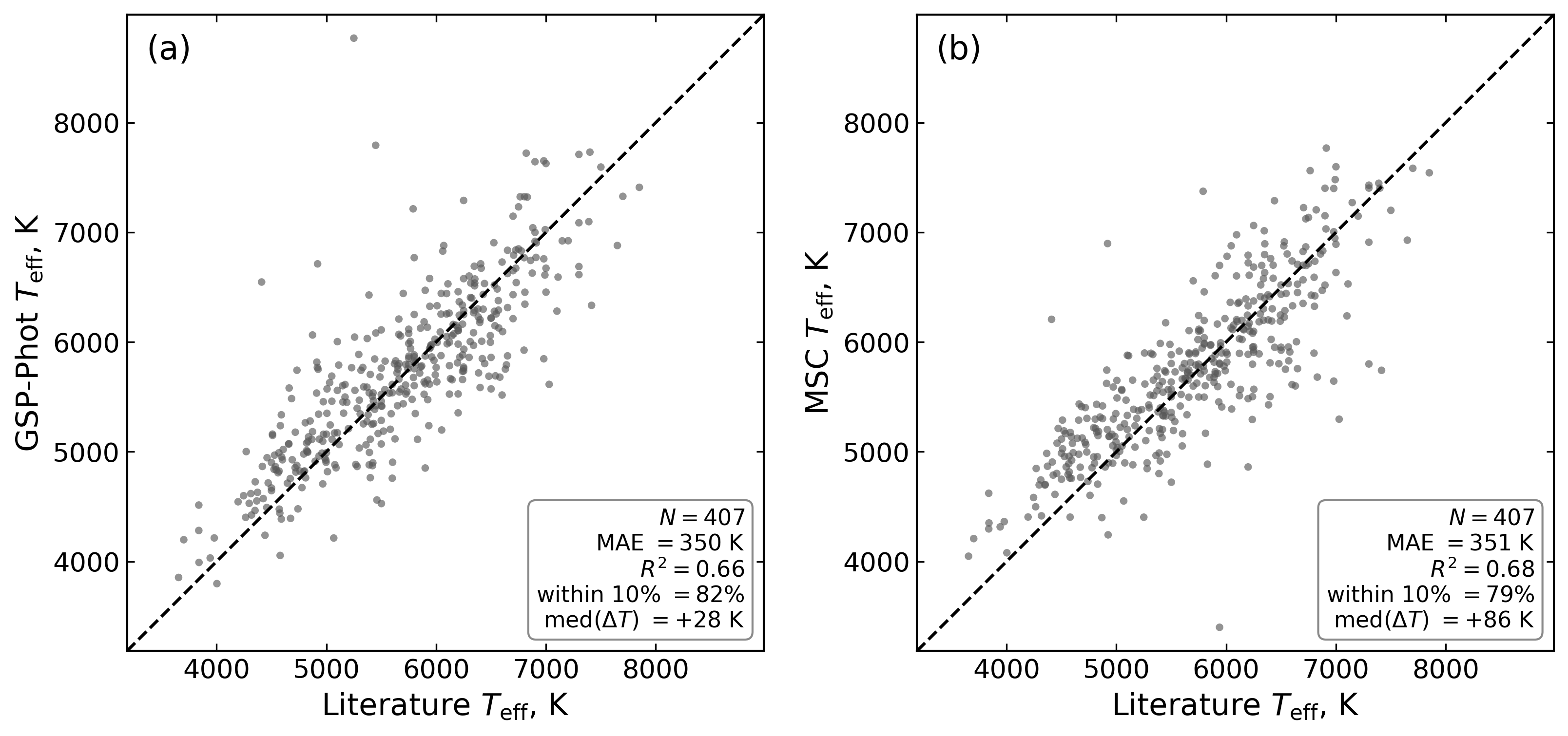}
\caption{Validation on overcontact systems from WUMaCat. (a) Literature $T_{\rm eff}$ versus GSP-phot values. (b) Literature $T_{\rm eff}$ versus MSC values. Dashed lines mark the 1:1 relation.}
\label{fig:label_overcontact}
\end{figure*}

We tested also a hypothesis that MSC estimates will perform better for cooler stars, where its training
grid is fully sampled.  We therefore compare both pipelines against
literature primary temperatures from the WUMa-type overcontact catalogue (WUMaCat)
\citep{WUMaCat}, which is dominated by systems with
$T_{\rm eff} < \SI{8000}{K}$.  Fig.~\ref{fig:label_overcontact} shows the
comparison for the $N = 407$ WUMaCat systems with $T_{\rm eff} < \SI{8000}{K}$
and valid GSP-phot and MSC estimates.  Agreement metrics are quoted in the
panel legends.  GSP-phot achieves a slightly higher fraction within 10\%
(81.8\% versus 79.4\%) and a lower median offset med$(\Delta T)$ ($+28$\,K versus $+86$\,K),
with comparable MAE (\SI{350}{K} versus \SI{351}{K}) and \replaced{Pearson correlation
($r = 0.81$ versus 0.82)}{$R^{2}$ ($0.66$ versus $0.68$)}.  Even for the overcontact systems where MSC is
physically unconstrained, GSP-phot matches or marginally outperforms MSC in some terms,
while retaining the coverage advantage established in
Table~\ref{tab:gsp_coverage}.

Combining the three arguments above, we adopt uncorrected GSP-phot values as
the primary training labels for our models. Because GSP-phot underestimates hot primaries relative to DEBCat for $T_{\rm eff} > \SI{10000}{K}$, we evaluated the impact of applying a second degree polynomial correction with a \SI{2000}{K} Hermite blending zone above \SI{10000}{K} prior to data stratification (detailed in Appendix~\ref{app:teff_correction}). However, subsequent testing on the stratified data against both GSP-phot and literature datasets (DEBCat and WUMaCat) demonstrated that models trained on uncorrected labels achieve superior performance, whereas the polynomial correction introduces distortions into the predictions even for cooler stars (increasing median absolute residuals from \SI{271}{K} to \SI{494}{K} on DEBCat and from \SI{112}{K} to \SI{151}{K} on WUMaCat; Fig.~\ref{fig:teff_corr_ablation}). We therefore retain the unmodified GSP-phot $T_{\rm eff}$ labels. Finally, because objects with $T_{\rm eff} > \SI{10000}{K}$ constitute only 1.5\% of valid GSP-phot labels and the target distribution spans more than an order of magnitude, we apply a $\log_{10}(T_{\rm eff})$ transformation to the target labels across the entire dataset during training to stabilise variance, inverting predictions back to linear kelvin for all evaluations.

\subsection{Interstellar extinction and reddening}

Interstellar dust scatters and absorbs stellar light, causing a wavelength dependent attenuation known as interstellar extinction. This phenomenon inherently reddens the observed photometric colours of a star, altering its spectral continuum and causing heavily obscured, hot stars to appear photometrically identical to unreddened, cooler stars. Consequently, training a ML model to predict effective temperatures from broad-band photometry alone will inevitably result in the systematic underestimation of temperatures for systems located in dusty regions of the Galactic plane.

While the GSP-phot pipeline provides an estimate of the monochromatic line of sight extinction ($A_0$), these internal values are strictly unsuitable for our predictive modelling. The Apsis GSP-phot module derives $A_0$ and $T_{\rm eff}$ simultaneously via a Bayesian forward modelling Markov chain Monte Carlo  approach \citep{GSPphot}. Because low resolution BP/RP spectra are affected in nearly identical ways by a decrease in surface temperature and an increase in dust attenuation, the resulting pipeline values suffer from a severe temperature-extinction degeneracy. Utilising the GSP-phot $A_0$ parameter to predict $T_{\rm eff}$ introduces a fatal circular dependency, as the provided extinction is mathematically locked to the pipeline's own temperature estimate. Furthermore, relying on GSP-phot's $A_0$ during training precludes the usage of such models on objects without GSP-phot parameters, which are the main objectives of our work.

To break this degeneracy and incorporate a physically independent measure of interstellar reddening, we utilised the Galactic dust reddening and extinction service (DUST) hosted by the NASA/IPAC Infrared science archive\footnote{https://irsa.ipac.caltech.edu/applications/DUST/}. This service provides independent line of sight colour excess values, $E(B-V)$, derived from all sky far infrared thermal dust emission maps by integrating the recalibrated extinction measurements from \citet{Schlafly2011}, which update the foundational dust maps of \citet{Schlegel1998}. Supplying this external reddening feature avoids circular reliance on GSP-phot's internal $A_0$ parameter and provides a uniform extinction proxy for targets lacking GSP-phot solutions, although any underlying temperature--extinction biases already present in the GSP-phot $T_{\rm eff}$ training labels are still inherited by the models. Crucially, we made no attempt to analytically recalculate the intrinsic, dereddened colours. By supplying the DUST extinction as a standalone input feature, we permitted the ML model to autonomously determine how best to weight and incorporate this reddening information during training.

Because the \citet{Schlafly2011} maps are 2D maps providing total line of sight extinction integrated to infinity and we deliberately exclude parallax from our features to avoid circularity, the models lack a direct spatial depth proxy along the line of sight. To evaluate the impact of incorporating the 2D extinction feature across varying stellar distances, we trained baseline models both with and without the $E(B-V)$ feature for comparison across distance slices ($d = 1/\varpi$ for objects with $\varpi/\sigma_\varpi > 5$; Appendix~\ref{app:ebv_ablation} and Fig.~\ref{fig:ebv_distance_ablation}). Incorporating $E(B-V)$ improved performance for the majority of stars, which fall within regions of lower $E(B-V)$ values. Conversely, performance degraded at higher $E(B-V)$ values for closer objects located within \SI{3}{kpc}, where the 2D map overestimates foreground reddening. Because we intentionally omit parallax data, distinguishing these closer objects in high extinction directions remains a limitation of the model. To mitigate this limitation, we explored three modified transformations of the $E(B-V)$ parameter: \replaced{a hard clip excluding values exceeding $0.5$}{a hard clip applied at $0.5$ (setting all higher values to $0.5$)}, a hyperbolic tangent saturation mapping $E_{\max}\tanh(E(B-V)/\tau)$~\added{ with $E_{\max} = 0.5$ and $\tau = 0.2$}, and a logarithmic scaling $\ln(1 + E(B-V)/E_{\mathrm{ref}})~$\added{with $E_{\mathrm{ref}} = 0.5$}. However, as shown in Appendix~\ref{app:ebv_ablation} (Fig.~\ref{fig:ebv_transforms_ablation}), none of these adjustments outperformed using the raw $E(B-V)$ values directly. \added{This result is expected by construction: because decision-tree splits depend only on the rank ordering of a feature's values, strictly monotonic transformations such as $\tanh(E(B-V)/\tau)$ and $\ln(1 + E(B-V)/E_{\mathrm{ref}})$ leave a random forest essentially unchanged. More generally, this limitation stems from the missing distance information rather than the numerical scale of $E(B-V)$, as no transformation of 2D $E(B-V)$ alone can distinguish a nearby star from a distant one with the same integrated line-of-sight reddening.} Consequently, we retained the unadjusted $E(B-V)$ feature across our models. Extended results and interactive notebooks are provided in the project's GitHub repository\footnote{https://github.com/gabdeevmaksim/gaia\_eb\_rf\_teff}.

\subsection{Cluster membership features}
\label{sec:cluster_features}

Colour--temperature relations across the eclipsing binary catalogue are
non-linear and multi-modal: the same Gaia colour can correspond to
different physical regimes depending on extinction and orbital timescale.
To let a tree ensemble exploit this structure without an explicit
piecewise model, we summarise each object's position on that manifold by
soft membership in a small number of local clusters.

After the train/test split, $K$-means clustering with $K{=}5$ is fit only
in the training partition.  The clustering inputs are the same
eight standardised base features used by that model, the six Gaia
photometric quantities, $E(B{-}V)$, and
$f_{\mathrm{orb}}$. We used the StandardScaler to rescale each feature to zero mean and unit variance on the training partition,
\begin{equation}
  x' = \frac{x-\mu}{\sigma},
\end{equation}
where $\mu$ and $\sigma$ are estimated from the training sample and then
applied unchanged to held-out objects.  This places
magnitudes, colours, $E(B{-}V)$, and frequency on a common scale so that
$K$-means distances are not dominated by variables with larger raw units. After a StandardScaler fit on the training partition for each object, we compute the Euclidean distances $d_k$ to the five
centroids and convert them to soft probabilities
\begin{equation}
  p_k
  = \frac{(d_k+\varepsilon)^{-1}}
         {\sum_{j=1}^{K}(d_j+\varepsilon)^{-1}},
  \qquad k=0,\ldots,4,
\end{equation}
with a small $\varepsilon$ for numerical stability, so that
$\sum_k p_k=1$.  The five values
(\texttt{cluster\_prob\_0} \ldots \texttt{cluster\_prob\_4})
are appended to the original features for training and prediction.

\subsection{Additional Gaia eclipsing binary parameters}
\label{sec:additional_features}

In addition to the Gaia photometric features, we augment the 
inputs with quantities that are not contained in static photometry alone.
From the Gaia EB catalogue we include the
orbital frequency $f_{\mathrm{orb}}$, the
reciprocal of the fitted eclipse period derived from the Gaia
time series photometry.  This variable is available for all sources in our
sample and encodes the orbital timescale, which correlates with binary
geometry and evolutionary state independently of mean colour.

We further include three
continuous descriptors and one categorical label from the Gaia
eclipsing binary light curve processing
\begin{itemize}
  \item \texttt{global\_ranking} --- the global ranking of the adopted
    photometric solution among candidate models fitted to the Gaia
    light curve,
  \item \texttt{geom\_model\_reference\_level} --- the geometric reference
    level of the selected light curve template, encoding eclipse depth and
    morphology relative to the fitted baseline,
  \item \texttt{model\_type} --- the categorical light curve model class
    assigned to the system (e.g.\ ellipsoidal, single or double Gaussian
    eclipse profiles).
\end{itemize}
Together, these parameters summarise the shape and quality of the
Gaia eclipse fit rather than the mean broadband colours alone.
In the production configuration, \texttt{model\_type} is one-hot encoded
before training.

\section{Individual Random forest models }
\label{sec:four_models}

We adopt \replaced{random forests (RFs)}{RFs} as the models for this study \citep{RF}.  An RF is a
CPU-efficient ensemble of decision trees that requires no specialised
hardware. It is robust to heterogeneous tabular inputs, and is widely used as a
baseline to demonstrate that a proposed feature set and label strategy can
recover the target of interest.  Our aim here is therefore to establish that
the photometric and eclipsing binary features described above support
$T_{\mathrm{eff}}$ prediction for Gaia binaries. More elaborate architectures, which are discussed in Sect.~\ref{sec:conclusions},
can be explored once the concept presented in the paper is shown to work.

We train four independent RF models that share a common GSP-phot temperatures
 target
definition predicted in
$\log_{10}(T_{\mathrm{eff}})$ space across the entire temperature range (Sect.~\ref{sec:label_selection}), but differ in their input
features.
Hyperparameter optimisation and the metrics used to score the models are
described in the next Sect.~\ref{sec:optimisation}.

For every model we apply an 80/20 train--test split with a fixed random seed
(\texttt{random\_state} $= 42$).  Because the catalogue temperature
distribution is strongly skewed, cool stars dominate, while objects above
$\SI{10000}{K}$ are rare, a purely random split would under represent the
hot tail in the held-out sample and bias hyperparameter selection toward the
majority cool population.  We therefore stratify each split so that the
$T_{\mathrm{eff}}$ distribution
is preserved between training and test partitions, allowing the optimisation
procedure to be evaluated on a
representative held-out set. Although each regressor is tuned on its own stratified 80/20 split (Table~\ref{tab:optuna_metrics}), all cross model comparisons (Sect.~\ref{sec:common_validation}, Table~\ref{tab:common_metrics}) and ensemble evaluations (Sect.~\ref{sec:pca_kde}, Table~\ref{tab:ensemble_holdout}) are conducted exclusively on a unified, leakage free common test sample $\mathcal{C}$ that is held out from the training partitions of all four models.
Table~\ref{tab:four_models} summarises the four members.

\begin{table*}[t!]
\centering
\caption{Design of the four RF models}
\label{tab:four_models}
\begin{tabular}{l c c c}
\hline
\hline
\textbf{Model} & \textbf{Training sample} & \textbf{Input features} & \textbf{Stratification} \\
\hline
Base
  & All valid GSP-phot labels
  & Gaia 6 + $E(B{-}V)$ + $f_{\mathrm{orb}}$
  & Teff strata (Sect.~\ref{sec:model_base}) \\
Flag1
  & GSP-phot quality flag\,$=$\,1
  & Same as base
  & As base, on flag\,$=$\,1 subset \\
Cluster
  & Same as base
  & Base features + $K{=}5$
  & Same as base \\
EB params
  & Same as base
  & Base features + EB light curve parameters
  & Teff strata $\times$ \texttt{model\_type} \\
\hline
\end{tabular}
\end{table*}

\subsection{Base model}
\label{sec:model_base}

The base model is the full catalogue photometric baseline.  Its eight inputs
are the six Gaia magnitudes and colours
($G$, $G_{\mathrm{BP}}$, $G_{\mathrm{RP}}$,
$G_{\mathrm{BP}}{-}G_{\mathrm{RP}}$, $G{-}G_{\mathrm{BP}}$,
$G{-}G_{\mathrm{RP}}$) together with line of sight reddening
$E(B{-}V)$ and the orbital frequency $f_{\mathrm{orb}}$
(Sect.~\ref{sec:additional_features}).
Stratification for the base model is performed on the original
temperatures.  All objects with $T_{\mathrm{eff}} > \SI{10000}{K}$ are placed
in a single stratum labelled ``hot'', so that the sparse high temperature
tail is not fragmented across empty quantile bins.  The remaining cooler
sample is partitioned into ten quantile bins.  The 80/20
split is then drawn so that each of the named strata appears in the same proportion in the training and test sets.
This construction keeps the held-out $T_{\mathrm{eff}}$ distribution aligned
with that of the training sample and provides a fair basis for subsequent
hyperparameter optimisation.

We note that the three Gaia magnitudes and three broad colours are strongly collinear, as the colours are exact linear combinations of the magnitudes, which would dilute impurity-based feature importance metrics. We retain the full six feature photometric set because a random forest selects, at each node split, a single feature that reduces impurity for the objects reaching that node and can use any member of a redundant group to partition either magnitude or colour directly. Restricting the Base model to a smaller non-redundant subset ($G_{\mathrm{BP}}{-}G_{\mathrm{RP}}$, $G{-}G_{\mathrm{RP}}$, $E(B{-}V)$, and $f_{\mathrm{orb}}$) lowered held-out test performance from \replaced{MAE \SI{496}{K} and $R^{2} = 0.718$}{MAE \SI{465}{K} and $R^{2} = 0.726$} to \replaced{MAE \SI{649}{K} and $R^{2} = 0.625$}{MAE \SI{620}{K} and $R^{2} = 0.607$}, confirming that the additional features still contribute to the predictive signal.

\subsection{Flag1 model}
\label{sec:model_flag1}

The Flag1 model uses the same eight features as the base regressor, but
restricts training and testing to objects whose GSP-phot temperatures are
classified as reliable.  We utilised the quality flags defined by
\citet{Avdeeva2024} for the GSP-phot temperatures.  Their work employs
ML classifiers (XGBoost, CatBoost, and LightGBM) to assess the
reliability of GSP-phot effective temperatures by comparing them against
high resolution spectroscopic catalogues APOGEE DR17 and GALAH DR3.  They
provide binary quality flags, 1 for reliable and 0 for unreliable, that
effectively filter out discrepant temperatures, achieving a precision of
approximately 90\% for values within a \SI{250}{K} variation from the
spectroscopic test temperatures.

We cross matched the Gaia eclipsing binary catalogue with the
dataset provided by \citet{Avdeeva2024} and labelled our objects by creating
a quality flag column.  Training is restricted
to sources with flag\,$=$\,1, yielding $N_{\mathrm{train}} = 569\,332$ and
$N_{\mathrm{test}} = 142\,334$.  The train--test split follows the same Teff
stratification scheme as the base model (Sect.~\ref{sec:model_base}), applied
to this quality-filtered subset.  Because of the filtering criteria of the
quality classifier, the resulting training set is heavily dominated by stars
cooler than $\SI{8000}{K}$.  Relative to the base model, flag1 therefore
trades catalogue coverage and hot star representation for a cleaner
photometric label set on an identical feature vector.

\subsection{Cluster model}
\label{sec:model_cluster}

The cluster model starts from the same eligible catalogue and the same
Teff-stratified 80/20 split as the base model
(Sect.~\ref{sec:model_base}).
After the split, a $K$-means model with $K{=}5$ is fitted on the
training features only as described in Sect.~\ref{sec:cluster_features} to create new features. It is expected that the forest therefore sees both
the raw photometric context of the base model and a non-linear partition of
colour--extinction--frequency space and can provide better predictions.

\subsection{EB-parameter model}
\label{sec:model_eb_params}

The EB-parameter model uses the same eligible temperature sample as base and
cluster, but augments the eight shared features with
light curve descriptors from the Gaia eclipsing binary catalogue
(Sect.~\ref{sec:additional_features}): \texttt{global\_ranking},
\texttt{geom\_model\_reference\_level}, and the categorical
\texttt{model\_type}.  The latter is one-hot encoded into six morphological
classes (ellipsoidal, single and double Gaussian, and mixed
ellipsoidal--Gaussian variants), giving 16 features in total.

$T_{\rm eff}$ stratification alone is not sufficient for this member. Light curve
morphology correlates both with binary evolutionary state and with the
temperature scale: for example, ellipsoidal and contact like templates are
preferentially associated with cooler systems, whereas some double Gaussian
eclipse morphologies appear across a broader temperature range.  A split that
matched only the $T_{\rm eff}$ histogram could therefore still leave the training and
test sets with mismatched mixes of \texttt{model\_type}, so that
hyperparameter choices would be tuned on a morphological composition that the
held-out sample does not share.

We therefore extend the base Teff strata
(Sect.~\ref{sec:model_base}) by crossing each cool quantile bin and the hot
stratum with the six \texttt{model\_type} classes, forming joint strata
\texttt{Teff-bin}$\times$\texttt{model\_type}.  The 80/20 split is drawn
within these joint strata, so that both the temperature distribution and the
morphological mix are preserved between train and test.

\begin{table*}[t!]
\centering
\caption{Train and held-out test metrics for the four RF models after Optuna search. MAE is in kelvin, ``$10\%$''
is the fraction within 10\% of the GSP-phot label, $R^{2}$ are
computed in linear K.}
\label{tab:optuna_metrics}
\begin{tabular}{l c c c c c c c c}
\hline
\hline
\textbf{Model} & \textbf{$N_{\mathrm{trees}}$} & \textbf{Depth}
  & \textbf{Train MAE} & \textbf{Test MAE}
  & \textbf{Train $10\%$} & \textbf{Test $10\%$}
  & \textbf{Train $R^{2}$} & \textbf{Test $R^{2}$} \\
\hline
Base
  & 260
  & 16
  & 423
  & 465
  & 77.9\%
  & 75.7\%
  & 0.776
  & 0.726 \\
Flag1
  & 400
  & 16
  & 151
  & 170
  & 95.1\%
  & 93.5\%
  & 0.942
  & 0.925 \\
Cluster
  & 320
  & 16
  & 422
  & 465
  & 78.1\%
  & 75.8\%
  & 0.777
  & 0.725 \\
EB params
  & 280
  & 16
  & 415
  & 455
  & 78.6\%
  & 76.4\%
  & 0.782
  & 0.738 \\
\hline
\end{tabular}
\end{table*}

\begin{figure*}[t!]
\centering
\includegraphics[width=\textwidth]{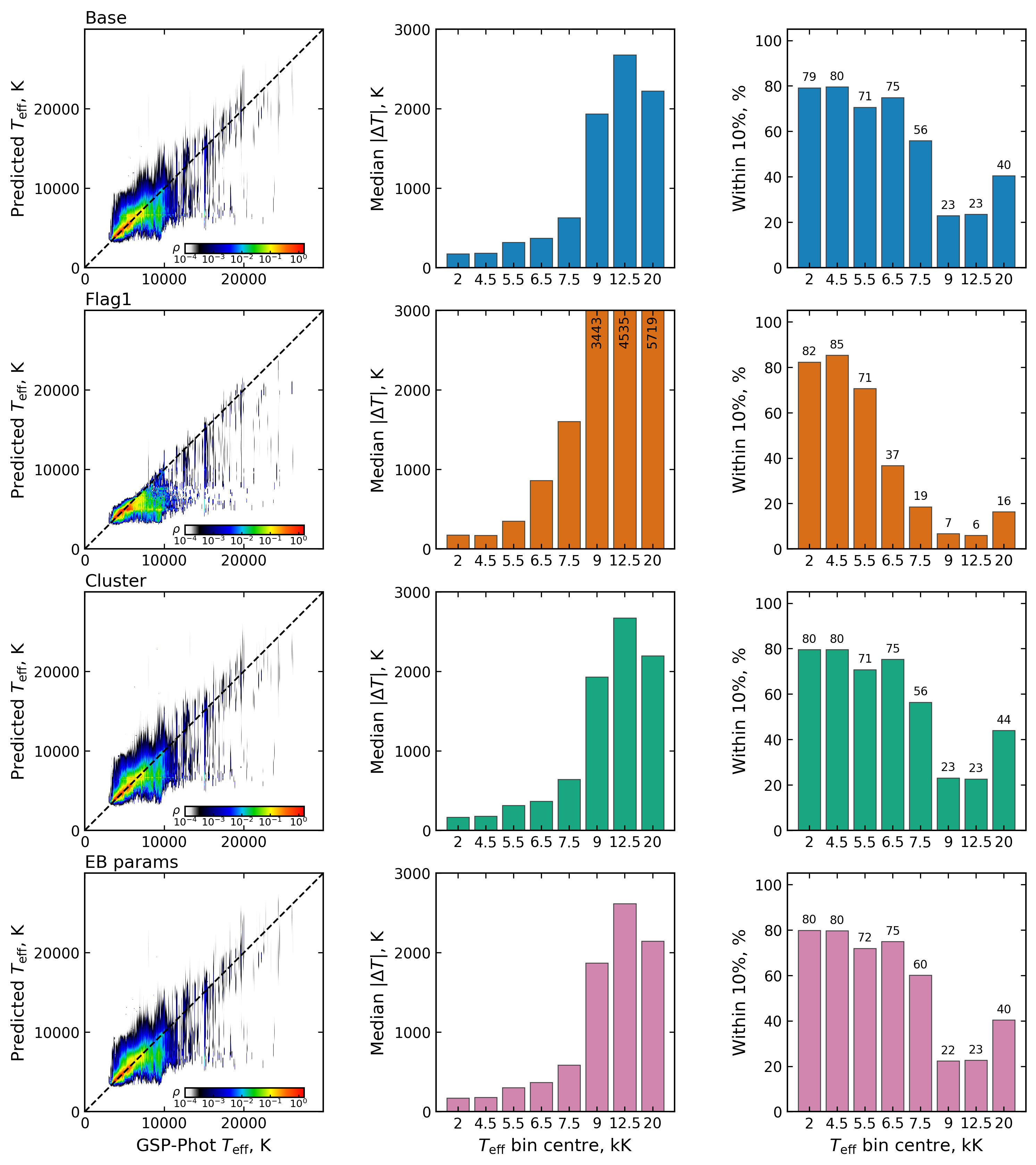}
\caption{Leakage free common validation for the four RF
models.  
Rows (top to bottom): Base, Flag1, Cluster, EB params models.
Columns (left to right): GSP-phot $T_{\mathrm{eff}}$ versus predicted GMM PDFs for
$T_{\mathrm{eff}}$ (clarifications are in the text), median $|\Delta T|$ per
$T_{\mathrm{eff}}$ bin, Flag1 hot-bin medians (the values exceeding 3000 K y-axis upper range are written on the corresponding bin), fraction of objects with
relative error $\le 10\%$ per bin.
}
\label{fig:common_validation}
\end{figure*}

\begin{figure}[t!]
\centering
\includegraphics[width=0.95\columnwidth]{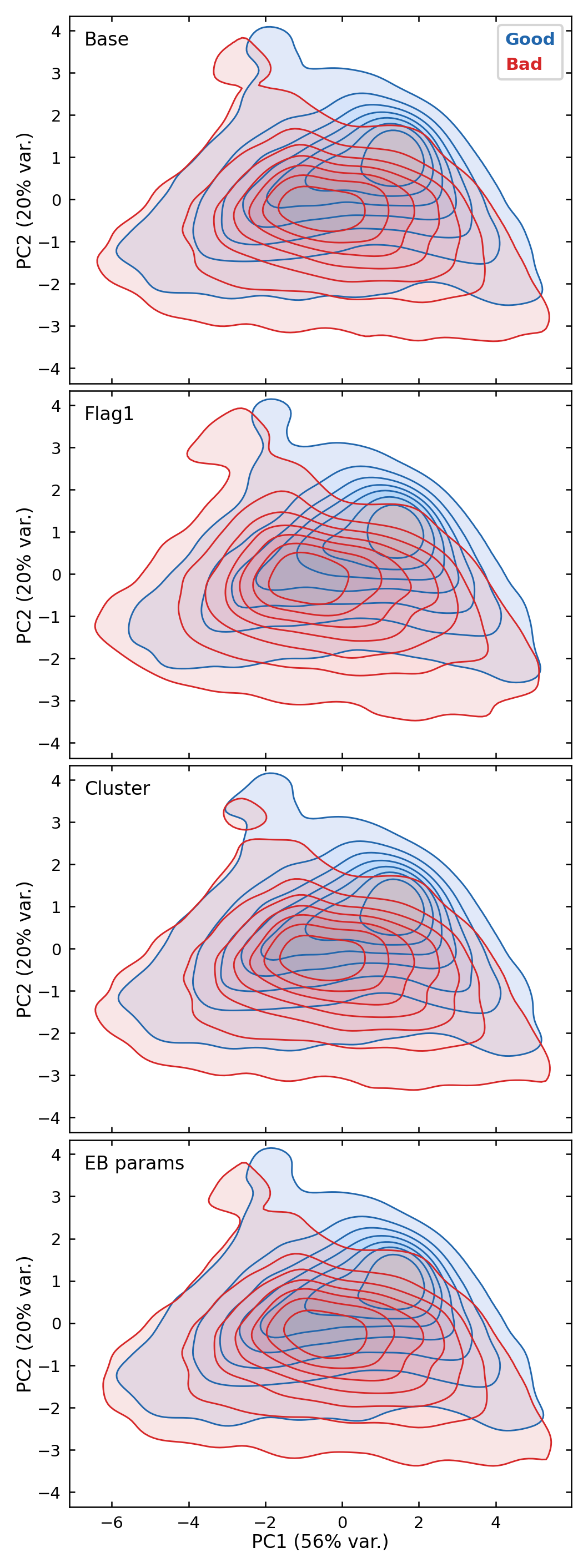}
\caption{KDEs of good (blue) versus bad (red) relative error populations for the four RF models.
}
\label{fig:pca_kde_good_bad}
\end{figure}

\section{Hyperparameter optimisation and validation}
\label{sec:optimisation}

\subsection{Hyperparameter optimisation}
\label{sec:optuna}

The four RF models of Sect.~\ref{sec:four_models} are trained with
identical Optuna search settings.  Rather than minimising a point estimate
loss alone, we score each candidate forest by a probabilistic criterion that
uses the full set of tree predictions, and we explicitly penalise
configurations that fit the training partition much better than the validation partition.  All definitions are collected in
Appendix~\ref{app:crps_objective}.

For a given trial, the RF yields one prediction per tree for every object.
We summarise that empirical ensemble by a Gaussian mixture model (GMM) \citep{GMM} with
$K{=}5$ components and evaluate the continuous ranked probability score
(CRPS) of the mixture against the true effective temperature.  Lower CRPS
indicates a sharper and better calibrated predictive distribution.  Because
CRPS evaluation on the full partition is expensive, we compute it on a fixed
random subsample of $n{=}20\,000$ objects per partition, after transforming predictions and labels back to linear kelvin.
Large forests can drive training CRPS far below validation CRPS without
improving generalisation.  We therefore minimise a complex metric:
\begin{equation}
  \mathcal{L}
  = \mathrm{CRPS}_{\mathrm{val}}
  + \bigl|\mathrm{CRPS}_{\mathrm{train}} - \mathrm{CRPS}_{\mathrm{val}}\bigr|,
  \label{eq:optuna_objective}
\end{equation}
where $\mathrm{CRPS}_{\mathrm{val}}$ and $\mathrm{CRPS}_{\mathrm{train}}$ are calculated on the validation and training partitions, respectively. The second term discourages trials whose train--val gap
is large even when the validation CRPS itself looks competitive.

Optuna samples
$n_{\mathrm{estimators}}\in[200,400]$ (step 20),
$\mathrm{max\_depth}\in[8,16]$,
$\mathrm{min\_samples\_split}\in[2,10]$,
$\mathrm{min\_samples\_leaf}\in[2,6]$, and
$\mathrm{max\_features}\in\{\texttt{"sqrt"},\,0.8,\,1.0\}$,
for up to 150 trials, stopping after 20 consecutive trials without
improvement of $\mathcal{L}$. 
The final model of each configuration is refit on the full training
partition with the selected hyperparameters.

Table~\ref{tab:optuna_metrics} reports standard evaluation metrics (defined in Appendix~\ref{app:point_metrics}) on the
training partition and on the held-out test set for the four production
models after this constrained search.  MAE gaps between train and test samples are modest
(\replaced{20--44\,K}{19--43\,K}), indicating that the capacity limits and overfit penalty
together keep the forests from collapsing onto the training sample.
Alongside MAE we report the fraction of predictions within 10\% error compared to the expected value.  Absolute kelvin errors are dominated by hot stars and are not
directly comparable across the full $\sim$3--40\,kK range spanned by the
catalogue. At the same time a fixed relative threshold is scale free, so the same quality cut can be read in cool and hot bins alike, and it provides a practical
summary of photometric $T_{\mathrm{eff}}$ catalogue usefulness.

\subsection{Leakage free common validation}
\label{sec:common_validation}

The native test point metrics in Table~\ref{tab:optuna_metrics} are not
directly comparable across models.  Flag1 is trained and tested only on
objects with GSP-phot quality flag~$=1$, so its held-out MAE of
170\,K describes a cleaner, cooler biased subset.  Base and cluster
share one Teff-stratified split, whereas EB params uses the same random
seed and test fraction but stratifies jointly on Teff and
\texttt{model\_type}, yielding a near independent test partition.
Intersection of the two test sets is only
$\sim$50\,k objects. Evaluating Flag1 on the full base test set would also be
invalid: roughly 44\% of those rows belong to Flag1's training partition.

We therefore construct a single leakage free common sample that is
out of training for every regressor,
\begin{equation}
  \mathcal{C}
  = \bigl(\mathrm{base\_test} \cap \mathrm{eb\_params\_test}\bigr)
    \setminus \mathrm{flag1\_train}.
  \label{eq:common_ids}
\end{equation}
Cluster shares the base split, so it need not appear in the set algebra.
The resulting set contains $N{=}28\,252$ objects
($22\,609$ with flag~$=0$ and $5\,643$ with flag~$=1$).  Predictions for
base, cluster, and EB params are taken from their stored test outputs
restricted to these IDs, Flag1 is re-evaluated on the full common set
(predominantly flag~$=0$ objects never seen in its training). \added{Because excluding the Flag1 training partition removes $80\%$ of the high-quality ($\mathrm{flag}=1$) objects while retaining all $\mathrm{flag}=0$ objects in the test intersection, $\mathcal{C}$ is heavily dominated ($80.0\%$) by low-quality $\mathrm{flag}=0$ targets, compared with $\sim 44\%$ in the full labelled sample. This composition is the primary reason why the error metrics on $\mathcal{C}$ (e.g.\ Base $\mathrm{MAE} = \SI{625}{K}$, Table~\ref{tab:common_metrics}) are worse than the native test metrics (e.g.\ Base $\mathrm{MAE} = \SI{465}{K}$, Table~\ref{tab:optuna_metrics}).}

Table~\ref{tab:common_metrics} summarises global point metrics on this
common sample. Fig.~\ref{fig:common_validation} shows, for each
model, the GSP-phot versus GMM probability density function (PDF) for predicted $T_{\mathrm{eff}}$, the
median absolute error per temperature bin, and the fraction of objects
within 10\% per bin.  To calculate PDF we evaluated for each object the GMM predictive density along predicted $T_{\mathrm{eff}}$ and accumulated at the corresponding GSP-phot
$T_{\mathrm{eff}}$. Colours show \replaced{$\log_{10}$ of the summed probability
density}{the summed probability density $\rho$ on a logarithmic scale} on a $500\times500$ grid.

On this fair comparison Flag1 is clearly the
weakest (MAE $\sim$909\,K, $R^{2}{=}0.348$), as expected for a model
trained only on flag~$=1$ stars and then scored mostly on flag~$=0$
objects. Nevertheless, it looks more dense in the area of cool stars and has the largest amount of objects under the 10\% threshold. Base, cluster, and EB~params are close to one another, with
EB~params slightly ahead with the MAE 615\,K and
$R^{2}{=}0.703$ and predicts more objects within 10\% threshold across most temperature bins. Figure~\ref{fig:common_validation} also reveals a pronounced performance dichotomy between cool and hot temperature regimes. Below \SI{7500}{K}, the full catalogue models achieve robust results, with median absolute errors $< \SI{400}{K}$ ($\Delta T_{\mathrm{eff}}/T_{\mathrm{eff}} \lesssim 5\text{--}6\%$) and \replaced{$71\text{--}85\%$}{$71\text{--}80\%$ (up to $85\%$ for Flag1 below \SI{5500}{K})} of predictions within the $10\%$ relative error threshold. Above \SI{9000}{K}, performance degrades significantly, with median absolute errors \replaced{exceeding \SIrange{2000}{3500}{K}}{ranging from $\sim$\SIrange{1900}{2700}{K} for the full catalogue models (and \SIrange{3443}{5719}{K} for Flag1)} ($\Delta T_{\mathrm{eff}}/T_{\mathrm{eff}} \gtrsim 15\text{--}25\%$) and the fraction within $10\%$ dropping to \replaced{$22\text{--}44\%$}{$22\text{--}23\%$ in the $9\text{--}12.5\,\mathrm{kK}$ bins and $40\text{--}44\%$ in the $20\,\mathrm{kK}$ bin ($6\text{--}16\%$ for Flag1)}. This degradation is physically expected due to Rayleigh--Jeans saturation in optical bands, compounded by the scarcity of hot stars ($T_{\mathrm{eff}} > \SI{10000}{K}$ represent only $\sim 1.5\%$ of the GSP-phot labels). Adopting relative uncertainties ($\Delta T_{\mathrm{eff}}/T_{\mathrm{eff}}$; Appendix~\ref{app:point_metrics}) across all temperature regimes is therefore essential to evaluate the physical reliability of the predictions, and catalogue predictions for hot stars ($T_{\mathrm{eff}} > \SI{9000}{K}$) carry low reliability and should be treated with caution.

\begin{table}[t]
\centering
\caption{Point metrics on the leakage free common sample.  MAE is in kelvin, ``$10\%$''
is the fraction within 10\% of the GSP-phot label, $R^{2}$ are
computed in linear K.}
\label{tab:common_metrics}
\begin{tabular}{l c c c}
\hline
\hline
\textbf{Model} & \textbf{MAE} & \textbf{$10\%$}
  & \textbf{$R^{2}$} \\
\hline
Base       & 625 & 67.6\% & 0.698 \\
Flag1      & 909 & 59.1\% & 0.348 \\
Cluster    & 625 & 67.9\% & 0.697 \\
EB params  & 615 & 68.4\% & 0.703 \\
\hline
\end{tabular}
\end{table}

\section{PCA--KDE model selection}
\label{sec:pca_kde}

Our working hypothesis was that, for each model
separately, good and bad predicted objects occupy partially
separable regions of a shared parameter space, so
that a per model density contrast between those classes could later drive
an ensemble selector.  All definitions of the densities and
selection rules are collected in Appendix~\ref{app:pca_kde}.

Following the within $10\%$ threshold of
Sect.~\ref{sec:optimisation}, we label each model prediction as
good or bad. An object is a good prediction for model~$m$ when
$|\hat{T}_m-T_{\mathrm{true}}|/T_{\mathrm{true}}\le0.1$,
and bad otherwise.
We evaluate this hypothesis on the same common sample
used in Sect.~\ref{sec:optimisation}.
A random $70/30$ split of \(\mathcal{C}\) yields the selector calibration partition ($N_{\mathrm{train}}{=}19\,776$) and holdout
($N_{\mathrm{hold}}{=}8\,476$).
On \(\mathcal{C}\), the bad fraction ranges from $\sim$32\%
(EB params) to $\sim$41\% (Flag1).

The common sample $\mathcal{C}$ is dominated ($80\%$) by low quality ($\mathrm{flag}=0$) targets, but this count imbalance does not place the high probability KDE region on the failure population. As detailed in Appendix~\ref{app:pca_kde} (Fig.~\ref{fig:pca_flag1_contours}), in the same PC1--PC2 space used for the density maps, good predictions (relative error $\le 10\%$) of $\mathrm{flag}=0$ and $\mathrm{flag}=1$ are offset with a centroid separation of $0.76\text{--}1.04$ across the four models (mean $0.96$), while failures are even more $\mathrm{flag}=0$ dominated ($92\text{--}97\%$). The good $\mathrm{flag}=1$ centroid lies $1.13\text{--}1.78$ away from the bad $\mathrm{flag}=0$ centroid and $1.13\text{--}1.39$ away from the bad $\mathrm{flag}=1$ centroid. Evaluating practical consequences on the held out $30\%$ partition ($8\,476$ objects; Fig.~\ref{fig:pca_flag1_bars}), objects falling inside the good $\mathrm{flag}=1$ region (defined from KDEs fit on the calibration partition only) achieve a probability of a good prediction of $0.84\text{--}0.90$, compared with $0.52\text{--}0.62$ outside it. Moreover, $\mathrm{flag}=1$ objects are over-represented among successes ($26\text{--}32\%$ of good predictions, against a $20\%$ base rate) and under-represented among failures ($3\text{--}8\%$).

Figure~\ref{fig:pca_kde_good_bad} tests the separation hypothesis in the
first two principal components of a shared feature space
($G$, $G_{\mathrm{BP}}$, $G_{\mathrm{RP}}$ and their colours, plus
$E(B{-}V)$ and orbital frequency).
Gaussian KDEs of the good and bad populations are shown for each model
separately.  The projection clearly shows that the two classes
occupy overlapping but visibly offset regions for every regressor,
which supports estimating a per model posterior
$P(\mathrm{bad}\mid\mathbf{z},m)$ from densities in PCA space and using
it as a selection score for our ensemble.

At a new point \(\mathbf{z}\) on the PCA plane we evaluate, for each model, the good and
bad class KDEs fitted on the calibration partition and convert them into
$P(\mathrm{good}\mid\mathbf{z},m)$. 
Three practical ensembles are then compared on the holdout, calculation details are in
Appendix~\ref{app:pca_kde}:
\begin{itemize}
  \item \emph{Soft KDE}: we calculate a weight which is proportional to probability for a model to give the good prediction $w_m\propto P(\mathrm{good}\mid\mathbf{z},m)$.
    If an object falls within the area of coverage of KDE, it receives a convex mixture of all four temperatures, with larger weight on models whose good class
    density is favoured at a point \(\mathbf{z}\).
  \item \emph{Hard KDE}:  we choose the best prediction with a minimal probability to have the bad prediction
   $\min_m P(\mathrm{bad}\mid\mathbf{z},m)$.
  \item \emph{Equal weight mean}: the arithmetic average of all predictions
    with no density information.
\end{itemize}

We report the four single models again, because the metrics are calculated on this smaller holdout partition. The oracle model always
uses the member closest to the true label.
Wherever the local mixture density of the KDEs for an object falls below the first
percentile of the training coverage, we treat the object as
out of coverage (OOC) and place a temperature predicted by the
EB-params model.

Table~\ref{tab:ensemble_holdout} summarises the calculated metrics on the holdout sample, including the median absolute error (MedAE; Appendix~\ref{app:point_metrics}).
Soft KDE attains the highest within $10\%$ fraction among practical
strategies ($69\%$), a narrow gain over equal weight averaging
($68.9\%$) and over the best single model, EB~params ($68.7\%$).
EB~params still has the lowest MAE ($618\,\mathrm{K}$ versus
$637\,\mathrm{K}$ for soft KDE). Hard KDE sits in between
($627\,\mathrm{K}$, $68.8\%$ within $10\%$).
While MAE is more sensitive to rare large residuals, median absolute errors of soft KDE are lower than for EB~params
($305$ versus $307\,\mathrm{K}$), so the MAE gap is driven by outliers.
Although the point prediction performances of Soft KDE, Equal-weight mean, and EB~params are statistically comparable, the primary purpose of the 2D PCA--KDE procedure is to assess whether an individual prediction is reliable or not and to assign spatial quality flags to the predicted objects, which neither a simple ensemble average nor a single regressor provides. Because the PCA--KDE densities must be calculated anyway to flag the predicted catalogue objects, using them for soft ensemble weighting incurs no additional complexity at deployment.
We therefore deploy soft KDE for catalogue temperatures, keep EB~params
as the OOC fallback, and reserve hard KDE as a discrete
diagnostic of which model the densities prefer.
The oracle within $10\%$ bound ($79.7\%$) and median absolute error of $192\, \mathrm{K}$  shows that further routing gains remain possible in principle.

\begin{table}[t!]
\centering
\caption{Metrics on the holdout sample.}
\label{tab:ensemble_holdout}
\begin{tabular}{l c c c}
\hline
\hline
\textbf{Strategy} & \textbf{MAE}, K & \textbf{MedAE}, K & \textbf{Within $10\%$} \\
\hline
Flag1          & 917 & 386 & 59.4\% \\
Base           & 627 & 313 & 68.0\% \\
Cluster        & 627 & 312 & 68.3\% \\
EB params      & 618 & 307 & 68.7\% \\
Equal-weight mean     & 647 & 305 & 68.9\% \\
Hard KDE            & 627 & 305 & 68.8\% \\
Soft KDE            & 637 & 305 & 69.0\% \\
Oracle                & 479 & 192 & 79.7\% \\
\hline
\end{tabular}
\end{table}

\subsection{Ensemble of four}
\label{sec:Ensemble_of_four}

\begin{figure}[t!]
\centering
\includegraphics[width=0.92\columnwidth]{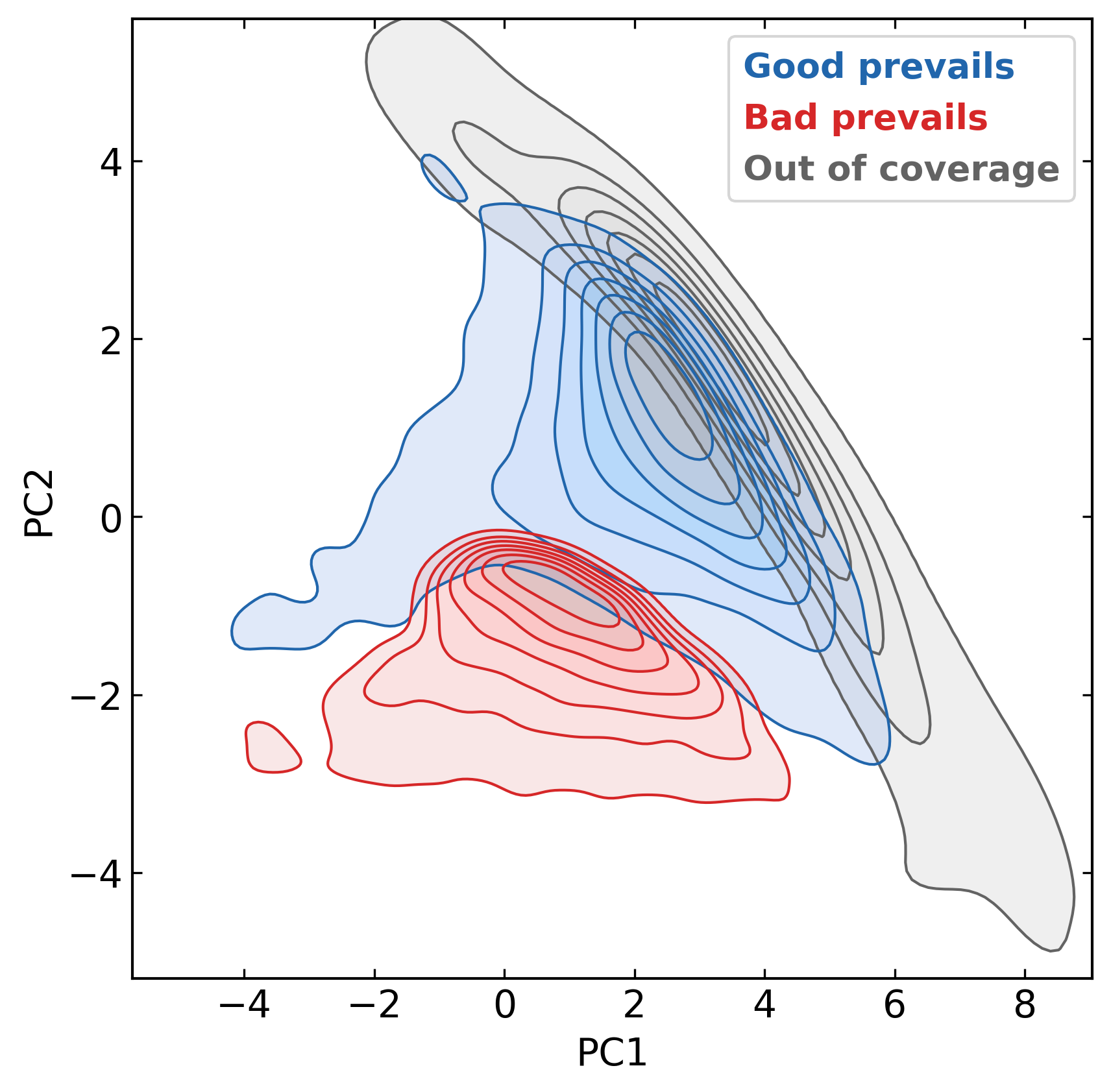}
\caption{Gaussian KDEs of good (blue), bad (red), and OOC objects (grey).}
\label{fig:ensemble_pca_regions}
\end{figure}

The soft-KDE selector was applied to catalogue objects that lack a
GSP-phot temperature ($N{=}847\,486$).
Of these, $711\,735$ (\replaced{$84,5\%$}{$84.0\%$}) are in coverage and $135\,751 $
(\replaced{$15.5\%$}{$16.0\%$}) are OOC. We define a criterion: if the model selected by hard KDE ($m^\star$)
has $P(\mathrm{good}\mid\mathbf{z},m^\star)>0.5$ we count the position on the PCA map as good.
On objects under the coverage the good region prevails for
$664\,137$ stars and the bad region for $47\,598$. Figure~\ref{fig:ensemble_pca_regions} shows Gaussian KDEs of these three populations.

\begin{figure}[t!]
\centering
\includegraphics[width=0.92\columnwidth]{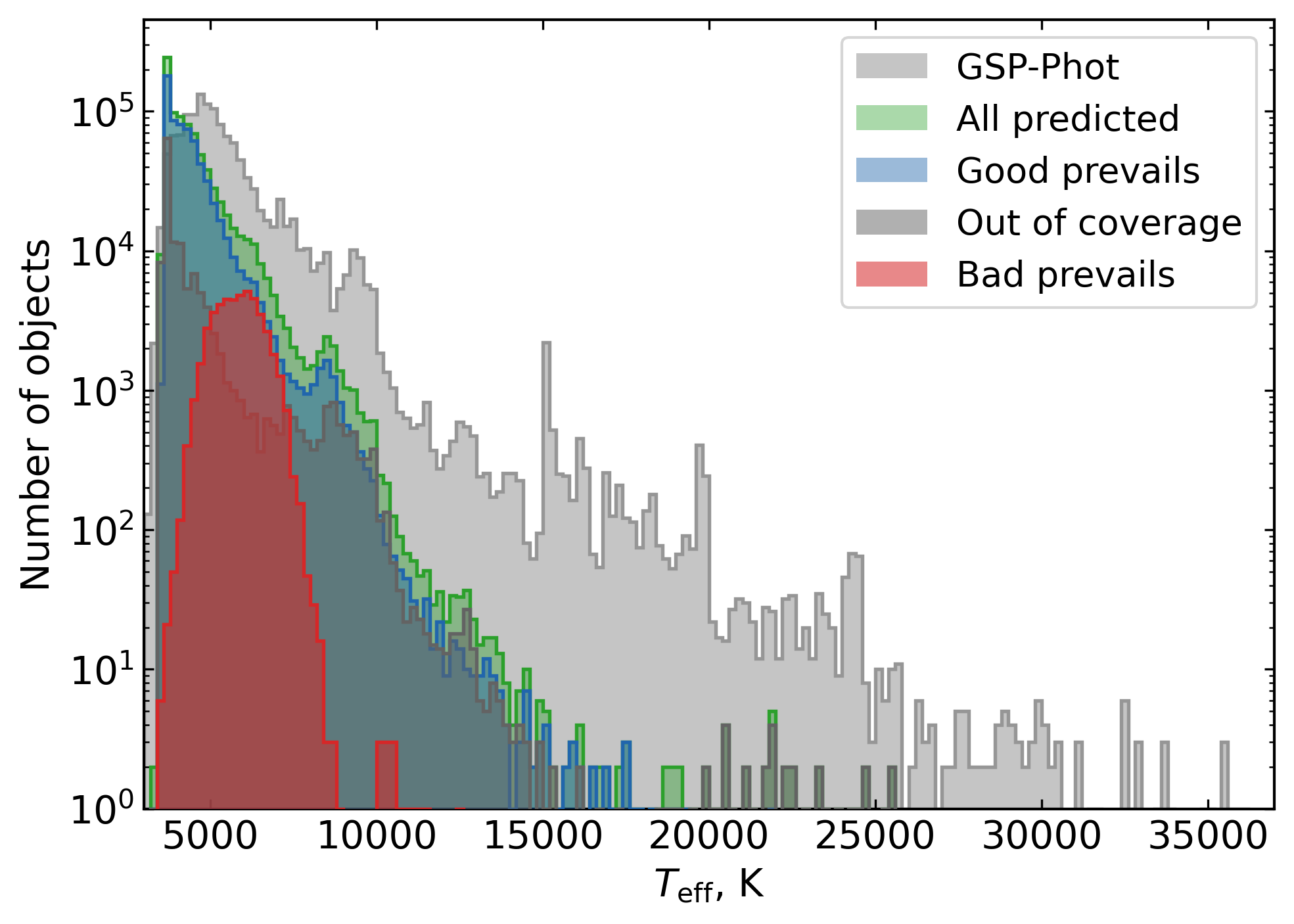}
\caption{Count histograms of $T_{\mathrm{eff}}$,
back to front: all GSP-phot temperatures, all
ensemble predictions, good, OOC, and bad 
objects.}
\label{fig:ensemble_region_teff}
\end{figure}

Figure~\ref{fig:ensemble_region_teff} shows the same split in temperature.
Relative to the full catalogue GSP-phot distribution, the ensemble
predictions are cooler and more strongly peaked (mode near
$\sim$4--5\,kK).
The good objects majority follows that cool peak. The bad
minority forms a secondary hump around $\sim$6000\,K. OOC
objects remain sparse per bin but extend further into the hot tail,
where the fallback must operate without a reliable local density contrast.

It is worth mentioning that the mean weight mass of the soft KDE selector is nearly balanced across the four models ($\sim$23--26\% each), even though the highest probability model under hard KDE is most often the EB~params or Flag1 model.
The predicted temperatures are therefore genuinely a result of the ensemble of four models.

\section{Results}
\label{sec:results} 

We showed that among Gaia photometric temperature products, GSP-phot is the
more suitable training baseline for the EB sample
(Sect.~\ref{sec:label_selection}).
It covers $1.28\times10^{6}$ of $2.17\times10^{6}$ cross-matched
sources ($58.8\%$), versus $49.5\%$ for MSC, and extends well above the
MSC/MARCS ceiling near \SI{8000}{K}
(Table~\ref{tab:gsp_coverage}, Figs.~\ref{fig:label_detached}
and~\ref{fig:label_overcontact}).
On cool overcontact systems GSP-phot also matches literature
temperatures at least as well as MSC, while retaining that coverage
advantage. GSP-phot nevertheless underestimates hot primaries relative to DEBCat.
However, testing on stratified data demonstrated that applying a polynomial hot star correction degrades overall accuracy and introduces distortion across the temperature scale (Sect.~\ref{sec:label_selection}, Appendix~\ref{app:teff_correction}); we therefore trained our models on the uncorrected GSP-phot labels.

We trained four Optuna tuned RF models that share the GSP-phot
target (predicted in $\log_{10}(T_{\mathrm{eff}})$ space) but differ in features and training selection
(Sects.~\ref{sec:four_models}--\ref{sec:optimisation}):
Flag1, Base, Cluster, and EB~params.
Parallax values were never used \added{as model inputs,} and the
predicted temperatures\replaced{~can serve as independent priors}{, acknowledging that the GSP-phot training labels themselves incorporate Gaia parallaxes at the pipeline level, can serve as parallax-independent priors} when absolute
parameters are later derived with Gaia distances
(Sect.~\ref{sec:additional_features}).

We suggested and tested the hypothesis that good and bad predicted objects can be separated using PCA--KDE plane (Sect.~\ref{sec:pca_kde}).
On the holdout sample we showed that soft KDE selection strategy reaches performance comparable to an Equal-weight average and the top individual model while providing essential spatial reliability and coverage flags for every object (Table~\ref{tab:ensemble_holdout}). We therefore adopted the soft PCA--KDE rule to combine the four RF models and label the reliability of each prediction.

The final catalogue of predicted values consisted of $N{=}847\,486$ objects.
Together with the $1.28\times10^{6}$ existing GSP-phot labels, the
cross-matched sample now has an expected GSP-phot effective temperature for
$2.12\times10^{6}$ sources ($97.9\%$ of the total Gaia EB catalogue), $46\,069$ objects
($2.1\%$) remain without a Teff because of missing input
features.
Each ML prediction is released with quality context derived from the
PCA--KDEs (Sect.~\ref{sec:Ensemble_of_four}):
the soft mixture temperature $\hat{T}_{\mathrm{sel}}$, an
OOC flag, and a hard KDE dominant model quality flag of whether
good or bad option prevails. As shown in Sect.~\ref{sec:common_validation}, predictions for hot stars ($T_{\mathrm{eff}} > \SI{9000}{K}$) exhibit large relative uncertainties and low reliability, and should be treated with caution. An interesting detail that merits further investigation  is that bad objects form a tight middle temperature island
near $\sim$\SI{6000}{K} (Fig.\ref{fig:ensemble_region_teff}).

The end to end workflow used in our work is configuration driven. The YAML files allow users to train and validate models, create PCA--KDEs with different number of dimensions and apply the chosen selector for an ensemble of models. 
The trained models\footnote{https://huggingface.co/Dedulek/gaia-eb-teff-models} and the input and the final datasets\footnote{ https://huggingface.co/datasets/Dedulek/gaia-eb-teff-datasets} are publicly available in the respective Hugging face repositories and can be used for recreation of the work result or for self purposes.

\section{Conclusion}
\label{sec:conclusions}
In this work we addressed the substantial gap in effective-temperature
estimates for the Gaia eclipsing binary catalogue.
About $41\%$ of the $2.17$~million cross matched sources lacked a
GSP-phot $T_{\mathrm{eff}}$.
Using an ensemble of four RF models built solely on
Gaia photometry, extinction, and EB light curve descriptors, we obtained expected GSP-phot temperatures for $847\,486$ of those
previously uncharacterised systems.

The enriched catalogue now provides an effective temperature for
$97.9\%$ of the sample. Although the point prediction accuracy of the soft PCA--KDE selector is statistically comparable to a simple ensemble average, the main purpose of the PCA--KDE framework is to evaluate whether each prediction is reliable or not. Catalogue releases include coverage and good/bad region flags derived from the PCA--KDE density maps so that users can restrict analyses to regions where the selector densities
are trusted.
Because parallax is excluded from the feature set, these temperatures
can be used as \replaced{independent radiative priors}{per-object parallax-independent priors} in light curve modelling
pipelines (e.g.\ ELISa), enabling subsequent determination of absolute
luminosities and radii with Gaia parallaxes, though distinguishing foreground objects within \SI{3}{kpc} in regions of high 2D $E(B{-}V)$ extinction remains a limitation of omitting distance information.

It remains important that the framework predicts the expected GSP-phot $T_{\mathrm{eff}}$ value for an object rather than a true physical $T_{\mathrm{eff}}$, and therefore inherits the systematics and biases of its
GSP-phot training labels, including the internal temperature--extinction ($T_{\mathrm{eff}}$--$A_0$) degeneracy.
Validation against literature catalogues also identified a cool bias and severe performance degradation for
hot stars ($T_{\mathrm{eff}}\gtrsim\SI{10000}{K}$). Because an empirical polynomial correction was found to introduce distortions into the predictions on stratified data, we retained uncorrected GSP-phot training labels; consequently, catalogue predictions for hot stars ($T_{\mathrm{eff}} > \SI{9000}{K}$) carry low reliability due to Rayleigh--Jeans optical colour saturation and sparse training representation, and must be treated with caution.
GSP-phot nevertheless supplies the largest homogeneous label sample
available for this population, and the RF plus soft PCA--KDE approach
is presently the most practical route to almost the full completion of EB temperature coverage with per object reliability flags.

We can also conclude that we proved a concept of using a parallax-free input feature philosophy. Looking ahead, the same approach can be hosted by more
effective learners such as neural networks and provide better results. \added{Furthermore, with the upcoming release of Gaia Data Release 4 (DR4), which will provide updated epoch photometry, expanded eclipsing-binary solutions, and refined Apsis/GSP-Phot parameters, our configuration-driven pipeline can be directly retrained on the DR4 labels. Until the DR4 eclipsing-binary and astrophysical parameter catalogues are released and validated, the present DR3-based catalogue offers a homogeneous set of priors and reliability flags for current binary modelling workflows, and will subsequently serve as a reference baseline for evaluating systematic temperature shifts between DR3 and DR4.} 

\begin{acknowledgements}
This work was supported by EU NextGenerationEU through the Recovery and Resilience Plan for Slovakia under project No. 09I03-03-V04-00262 and by a grant from the Slovak Research and Development Agency, Slovak Republic, under Contract No. APVV-24-0160.
\end{acknowledgements}

%

\bibliographystyle{aa}
\bibliography{bibliography}

\newpage
\appendix
\nolinenumbers

\section{Point-estimate diagnostics}
\label{app:point_metrics}

Throughout the paper we report residuals against a true effective
temperature \(T_i>0\) (the GSP-phot label unless stated
otherwise) and a predicted value \(\hat{T}_i\), both in linear kelvin.
For a sample of \(N\) objects define the absolute and relative residuals
\begin{equation}
  e_i = |\hat{T}_i - T_i|,
  \qquad
  \delta_i = \frac{e_i}{T_i}.
\end{equation}
All aggregates below are computed in linear \(T_{\mathrm{eff}}\) after
any log-target transform used during training has been inverted.

\subsection{Mean and median absolute error.}
\begin{equation}
  \mathrm{MAE}
  = \frac{1}{N}\sum_{i=1}^{N} e_i,
  \qquad
  \mathrm{MedAE}
  = \mathrm{median}\{e_i\}_{i=1}^{N}.
\end{equation}
MAE is the mean residual and is dominated by a minority of large
failures (typically hot or photometrically ambiguous objects).
MedAE tracks the typical object and is robust to that tail.
A rise in MAE with an almost unchanged MedAE therefore indicates
tail driven degradation rather than a shift of the bulk error
distribution (Sect.~\ref{sec:pca_kde}).

\subsection{Coefficient of determination.}
With \(\bar{T}=N^{-1}\sum_i T_i\),
\begin{equation}
  R^{2}
  = 1
  - \frac{\sum_{i}(\hat{T}_i-T_i)^{2}}
         {\sum_{i}(T_i-\bar{T})^{2}}.
\end{equation}
\(R^{2}\) measures the fraction of label variance explained by the
predictions.  We report train and test \(R^{2}\) for the native splits
(Table~\ref{tab:optuna_metrics}) as a compact regularisation check:
a large train--test \(R^{2}\) gap would signal overfitting even when
MAE gaps look modest.

\subsection{Within $10\%$ fraction.}
\begin{equation}
  f_{10}
  = \frac{1}{N}\,\bigl|\{i:\delta_i\le\tau\}\bigr|,
  \qquad \tau=0.10.
\end{equation}
Absolute kelvin errors are not comparable across the
\({\sim}3\)--\(40\,\mathrm{kK}\) range spanned by the catalogue, the
relative threshold \(\tau\) is scale-free and matches the good/bad
labels used by the PCA--KDE selector.

\replaced{\subsection{Median offset.}
\begin{equation}
  \mathrm{med}(\Delta T)
  = \mathrm{median}\{\hat{T}_i-T_i\}_{i=1}^{N}
\end{equation}
is distinct from MedAE: the former retains sign, the latter does not.}{}

\section{GSP-phot hot star correction and 2D extinction ablations}
\label{app:teff_correction}

To investigate whether compensating for the hot-star underestimation in GSP-phot prior to data stratification improves model performance (Sect.~\ref{sec:label_selection}), we tested a polynomial label correction.
Let \(T_{\mathrm{Phot}}\) denote the uncorrected GSP-phot value and \(T_0 = \SI{10000}{K}\).
Objects with \(T_{\mathrm{Phot}} \le T_0\) keep the photometric label,
for hotter stars we evaluated a literature calibrated polynomial offset
with a smooth onset at \(T_0\).

\subsection{Polynomial fit and coefficients.}
A second degree polynomial \(P(T)\) is fitted to
\(N_{\mathrm{fit}} = 32\) literature \(T_{\mathrm{eff}}\) measurements
from detached and overcontact eclipsing binary catalogues, using each
object's uncorrected GSP-phot temperature as the abscissa.
Minimising the RMS residual between \(P(T_{\mathrm{Phot}})\) and the
literature value yields, with \(T\) in kelvin,
\begin{equation}
  P(T) = a_0 + a_1 T + a_2 T^{2},
  \label{eq:teff_poly}
\end{equation}
where
\(a_0 = -7.314\times10^{3}\),
\(a_1 = 2.001\),
\(a_2 = -1.721\times10^{-5}\)
(fit RMS \(= 3209\,\mathrm{K}\)).

\subsection{Hermite blending above $T_0$ and ablation results}
\begin{figure*}[t!]
\centering
\includegraphics[width=\textwidth]{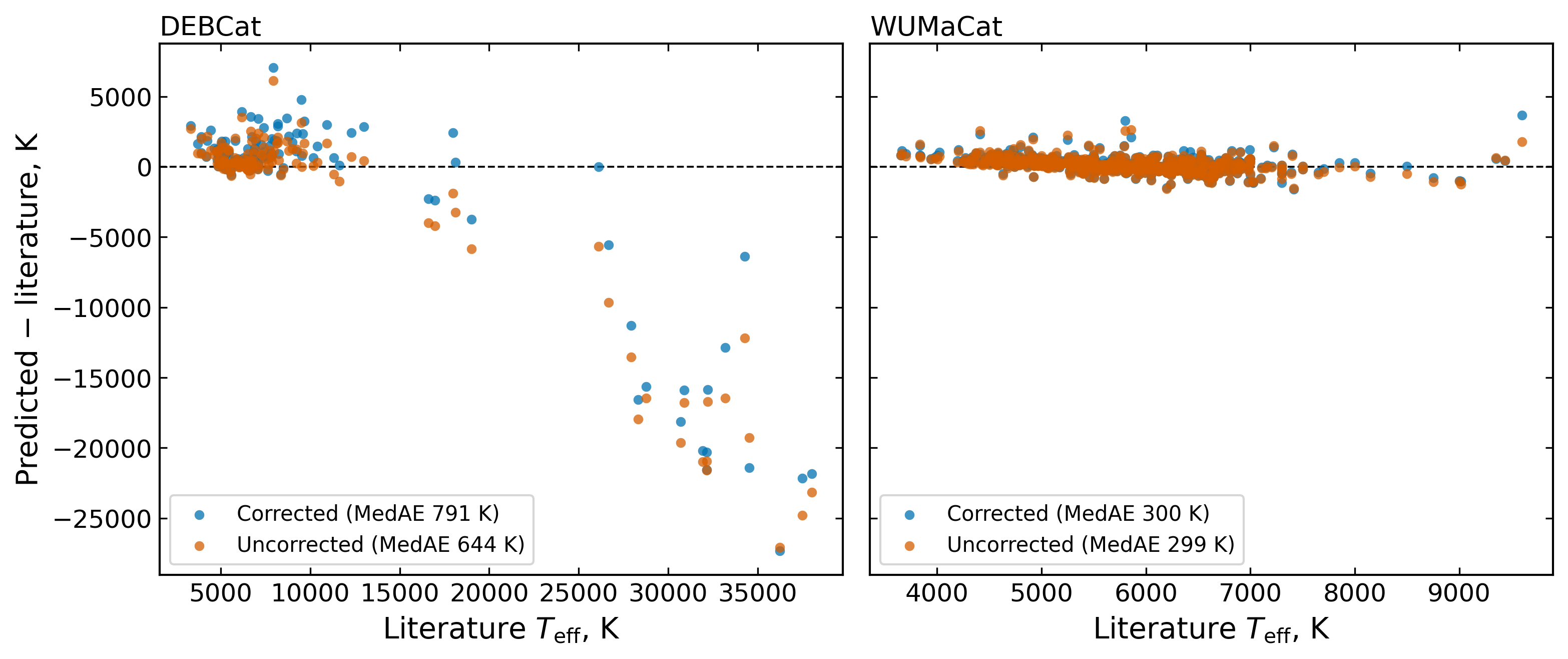}
\caption{Residuals ($\hat{T}_{\mathrm{eff}} - T_{\mathrm{lit}}$) against literature effective temperatures for DEBCat (left) and WUMaCat (right) validation samples, comparing models trained with corrected labels (blue) versus uncorrected GSP-phot labels (\replaced{red}{orange})}. 
\label{fig:teff_corr_ablation}
\end{figure*}

A step correction at {$T_0$} would introduce a
discontinuity in the label field.  We therefore ramp the offset over a
width \(W = \SI{2000}{K}\):
\begin{equation}
  t = \mathrm{clip}\!\left(\frac{T_{\mathrm{Phot}} - T_0}{W},\,0,\,1\right),
  \qquad
  \beta(t) = t^{2}\bigl(3 - 2t\bigr),
  \label{eq:hermite_blend}
\end{equation}
where \(\beta\) is the Hermite smoothstep (vanishing derivative at
\(t=0\) and \(t=1\)).  The corrected training label is
\begin{equation}
  T_{\mathrm{corr}}
  = T_{\mathrm{Phot}}
  + \beta(t)\,\bigl[P(T_{\mathrm{Phot}}) - T_{\mathrm{Phot}}\bigr].
  \label{eq:teff_corrected}
\end{equation}
As shown in Fig.~\ref{fig:teff_corr_ablation}, evaluating models trained with and without this correction on the stratified data against DEBCat and WUMaCat literature temperatures demonstrates that the models achieve higher accuracy without the polynomial correction \replaced{(median absolute residual \SI{271}{K} versus \SI{494}{K} on DEBCat, and \SI{112}{K} versus \SI{151}{K} on WUMaCat)}{on DEBCat, MedAE = \SI{644}{K} versus \SI{791}{K}, and almost no effect on WUMACat, \SI{299}{K} versus \SI{300}{K}}. We therefore retained uncorrected GSP-phot labels for all production models.

\subsection{Impact of 2D extinction and saturation transforms across stellar distances}
\label{app:ebv_ablation}
\begin{figure*}[t!]
\centering
\includegraphics[width=\textwidth]{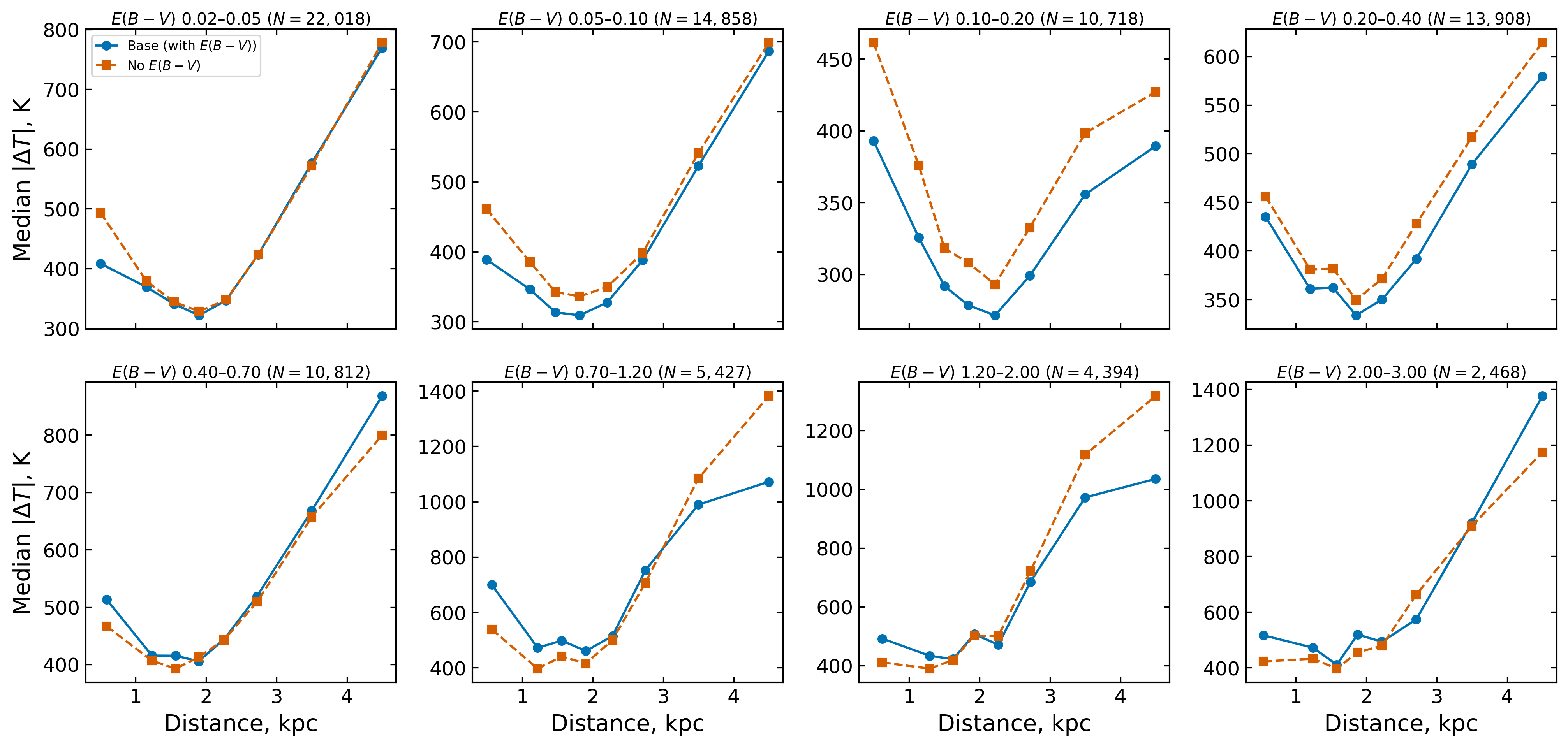}
\caption{Median absolute prediction residual versus stellar distance ($d = 1/\varpi$ in kpc, for $\varpi/\sigma_\varpi > 5$) across fixed $E(B{-}V)$ slices, comparing the Base model with $E(B{-}V)$ (blue) and without $E(B{-}V)$ (\replaced{red}{orange}).}
\label{fig:ebv_distance_ablation}
\end{figure*}

\begin{figure*}[t!]
\centering
\includegraphics[width=\textwidth]{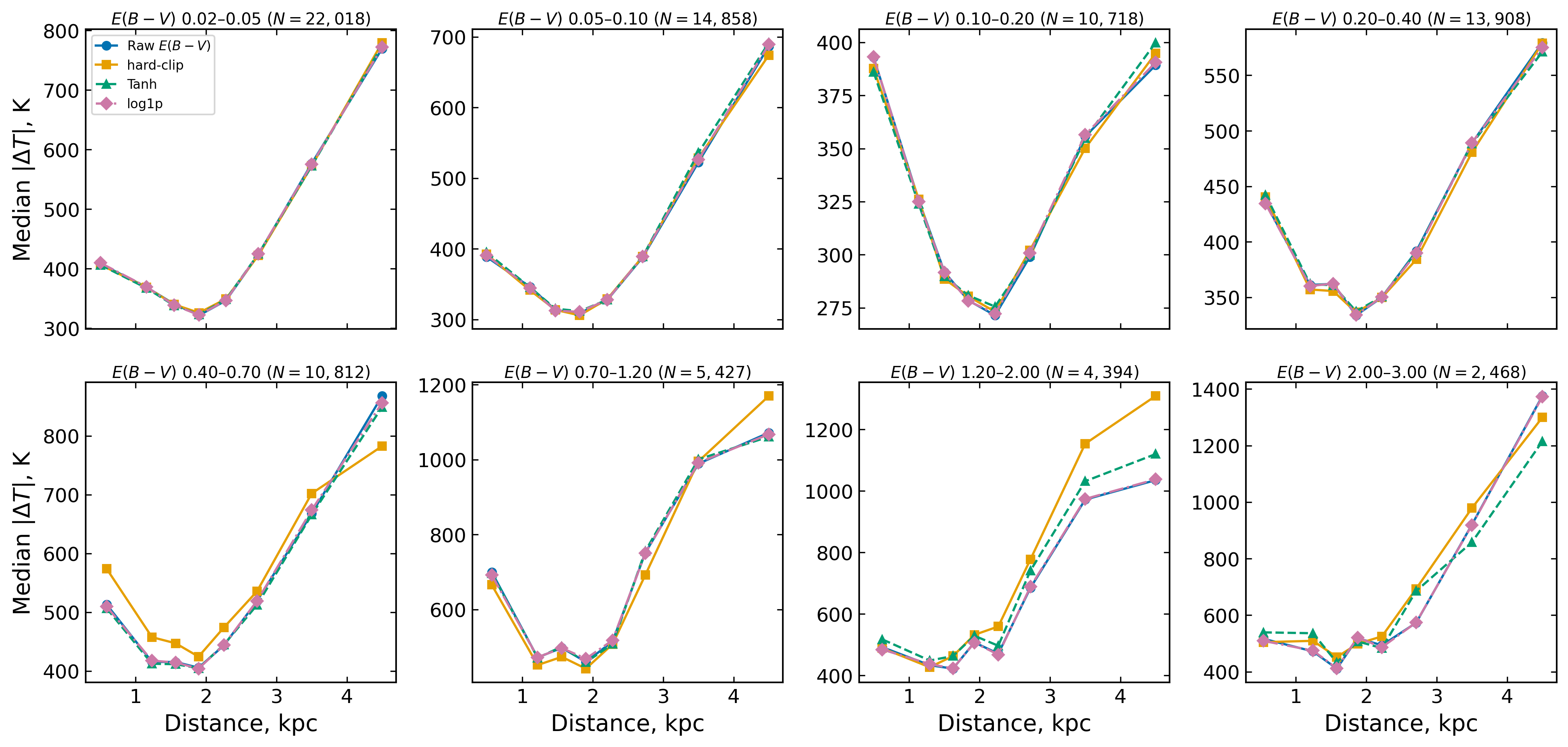}
\caption{Median absolute prediction residual versus stellar distance across fixed $E(B{-}V)$ slices for four extinction representations: raw $E(B{-}V)$, hard clip, hyperbolic tangent saturation ($\tanh$), and logarithmic scaling ($\mathrm{log1p}$).}
\label{fig:ebv_transforms_ablation}
\end{figure*}

Figure~\ref{fig:ebv_distance_ablation} compares the median absolute prediction error as a function of stellar distance ($d = 1/\varpi$ for targets with $\varpi/\sigma_\varpi > 5$) across eight slices of $E(B{-}V)$ for baseline models trained with and without the 2D \citet{Schlafly2011} $E(B{-}V)$ feature. Including $E(B{-}V)$ reduces errors for the majority of stars at low to moderate extinction, but degrades accuracy at high $E(B{-}V)$ ($\gtrsim 0.40$) for foreground stars within $d < \SI{3}{kpc}$. Figure~\ref{fig:ebv_transforms_ablation} compares raw $E(B{-}V)$ against three non-linear saturation transformations: \replaced{a hard clip ($\le 0.5$)}{a hard clip applied at $0.5$ (setting all higher values to $0.5$)}, a hyperbolic tangent mapping $E_{\max}\tanh(E(B{-}V)/\tau)$~\added{with $E_{\max} = 0.5$ and $\tau = 0.2$}, and a logarithmic scaling $\ln(1 + E(B{-}V)/E_{\mathrm{ref}})$~\added{with $E_{\mathrm{ref}} = 0.5$ }. None of the modified transforms improved upon raw $E(B{-}V)$\added{, as strictly monotonic transformations preserve feature rank ordering in decision-tree splits and cannot supply the missing line-of-sight distance information}.

\section{CRPS objective for random-forest mixtures}
\label{app:crps_objective}

\subsection{Mixture representation.}
Let \(\{t_{i,j}\}_{j=1}^{M}\) be the predictions of the \(M\) trees for
object \(i\).  We fit a \(K\)-component Gaussian mixture
(\(K{=}5\) during Optuna) to these values,
\begin{equation}
  p(y\mid i)
  = \sum_{k=1}^{K} w_{ik}\,
    \mathcal{N}\!\bigl(y,\,\mu_{ik},\,\sigma_{ik}^{2}\bigr),
  \label{eq:gmm_rf}
\end{equation}
with \(\sum_k w_{ik}=1\) and \(\sigma_{ik}>0\).

\subsection{CRPS of a Gaussian mixture.}
Following \citet{2000WtFor..15..559H}, the CRPS of
mixture~\eqref{eq:gmm_rf}
evaluated at the true label \(y_i\) admits the closed form
\begin{equation}
\begin{aligned}
  \mathrm{CRPS}(p_i,y_i)
  &= \sum_{k=1}^{K} w_{ik}\,
     A\!\bigl(y_i-\mu_{ik},\,\sigma_{ik}^{2}\bigr) \\
  &\quad
  - \tfrac{1}{2}\sum_{m=1}^{K}\sum_{n=1}^{K}
     w_{im}w_{in}\,
     A\!\bigl(\mu_{im}-\mu_{in},\,
             \sigma_{im}^{2}+\sigma_{in}^{2}\bigr),
\end{aligned}
\label{eq:crps_gmm}
\end{equation}
where
\begin{equation}
  A(\mu,v)
  = 2\sqrt{v}\,\phi\!\left(\frac{\mu}{\sqrt{v}}\right)
  + \mu\left[
      2\Phi\!\left(\frac{\mu}{\sqrt{v}}\right)-1
    \right]
\end{equation}
and \(\phi\), \(\Phi\) are the standard normal density and cumulative
distribution function.  The Optuna score uses the mean of
\(\mathrm{CRPS}(p_i,y_i)\) over the \(n{=}20\,000\) subsampled objects in
each partition.

\section{PCA--KDE selection formulae and class balance diagnostics}
\label{app:pca_kde}

\subsection{Error posterior.}
With class prior \(\pi_m\) equal to the bad fraction of model \(m\) on
the calibration partition, and KDE densities \(\hat f_{\mathrm{bad}}\),
\(\hat f_{\mathrm{good}}\),
\begin{equation}
  P(\mathrm{bad}\mid\mathbf{z},m)
  =
  \frac{\pi_m\,\hat f_{\mathrm{bad}}(\mathbf{z})}
       {\pi_m\,\hat f_{\mathrm{bad}}(\mathbf{z})
        +(1-\pi_m)\,\hat f_{\mathrm{good}}(\mathbf{z})},
  \label{eq:pca_kde_posterior}
\end{equation}
and \(P(\mathrm{good}\mid\mathbf{z},m)=1-P(\mathrm{bad}\mid\mathbf{z},m)\).

\subsection{Soft and hard selection.}
Soft weights
\(w_m(\mathbf{z})\propto P(\mathrm{good}\mid\mathbf{z},m)\),
renormalised so \(\sum_m w_m=1\), give
\(\hat{T}_{\mathrm{sel}}=\sum_m w_m\hat{T}_m\).
Hard selection returns
\(\hat{T}_{\mathrm{sel}}=\hat{T}_{m^\star}\) with
\(m^\star=\arg\min_m P(\mathrm{bad}\mid\mathbf{z},m)\).

\subsection{Treatment of OOC points.}
\label{app:ooc_math}
For each regressor $m$ and coordinate $\mathbf{z}$ on the PC1--PC2 grid, let $\hat{f}_{\mathrm{mix}}(\mathbf{z},m) = \pi_m\,\hat{f}_{\mathrm{bad}}(\mathbf{z}) + (1-\pi_m)\,\hat{f}_{\mathrm{good}}(\mathbf{z})$ denote the marginal mixture density in the denominator of Eq.~\eqref{eq:pca_kde_posterior}. In peripheral regions of the PCA plane where probability densities approach zero ($\hat{f}_{\mathrm{mix}}(\mathbf{z},m) \to 0$), posterior ratios become numerically ill-conditioned. We therefore define the coverage threshold $\tau_{\mathrm{cov}}$ as the first percentile ($P_1$) of the mixture density evaluated on the calibration partition ($N_{\mathrm{train}} = 19\,776$). Any target whose local mixture density falls below $\tau_{\mathrm{cov}}$ (including points where numerical density evaluates to zero) is flagged as OOC ($\mathrm{OOC}(\mathbf{z}) = 1$) and bypassed by the KDE ratio in Eq.~\eqref{eq:pca_kde_posterior}, receiving the fallback prediction from the top performing individual regressor ($\mathrm{EB\text{-}params}$):
\begin{equation}
  \hat{T}_{\mathrm{sel}}(\mathbf{z}) =
  \begin{cases}
    \displaystyle\sum_{m=1}^{4} w_m(\mathbf{z})\,\hat{T}_m(\mathbf{z}), & \text{if } \mathrm{OOC}(\mathbf{z}) = 0, \\[10pt]
    \hat{T}_{\mathrm{EB\text{-}params}}(\mathbf{z}), & \text{if } \mathrm{OOC}(\mathbf{z}) = 1.
  \end{cases}
  \label{eq:ooc_fallback}
\end{equation}

\subsection{Sensitivity to quality flag balance in $\mathcal{C}$.}
\label{app:pca_kde_balance}
\begin{figure*}[t!]
\centering
\includegraphics[width=0.9\textwidth]{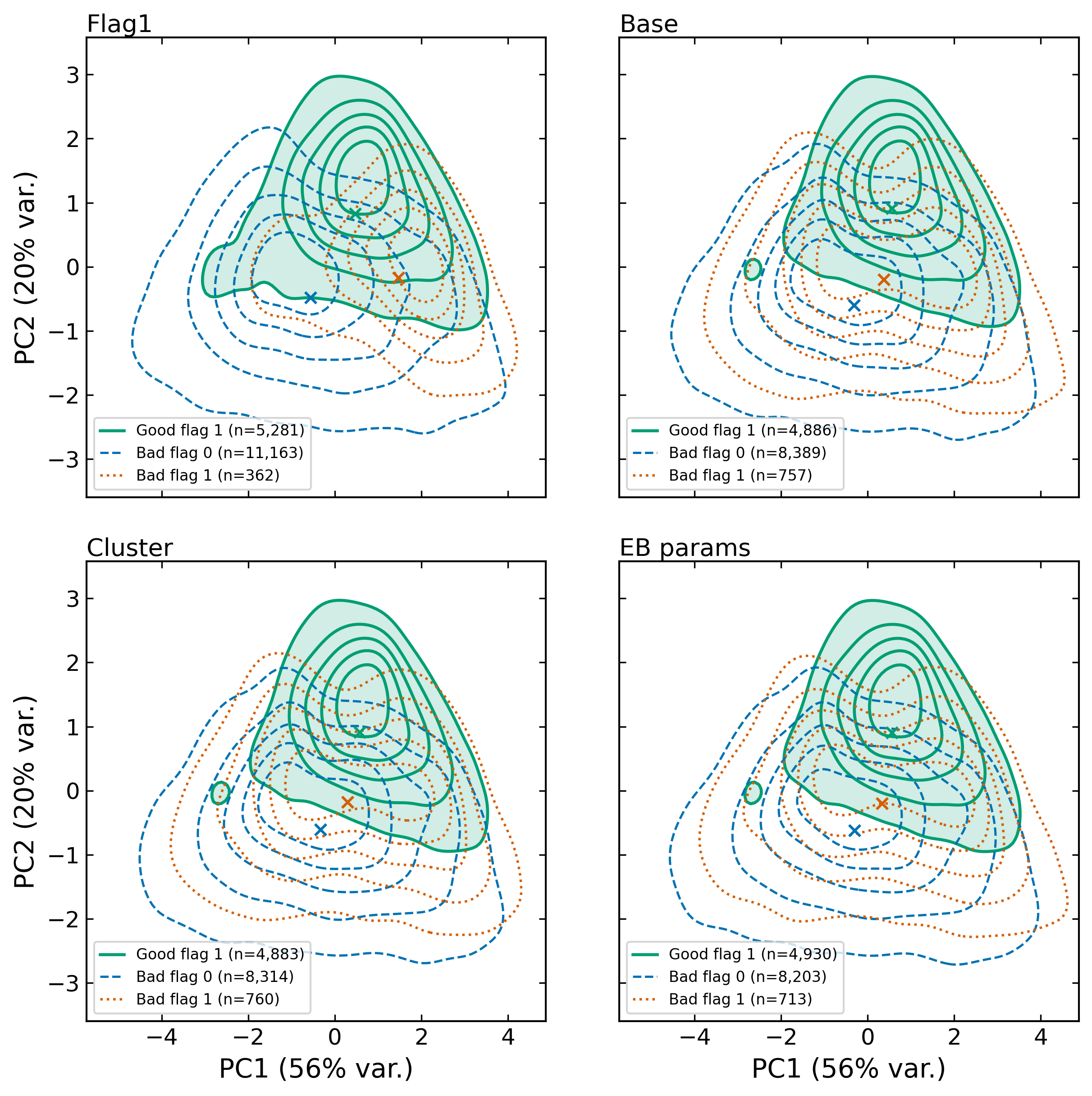}
\caption{PC1--PC2 KDE contours comparing the good $\mathrm{flag}=1$ population (green solid) against the bad $\mathrm{flag}=0$ (blue dashed) and bad $\mathrm{flag}=1$ (\replaced{red dotted}{orange dotted}) populations for the four RF models. Crosses and circles mark the respective population centroids.}
\label{fig:pca_flag1_contours}
\end{figure*}

\begin{figure}[t!]
\centering
\includegraphics[width=\columnwidth]{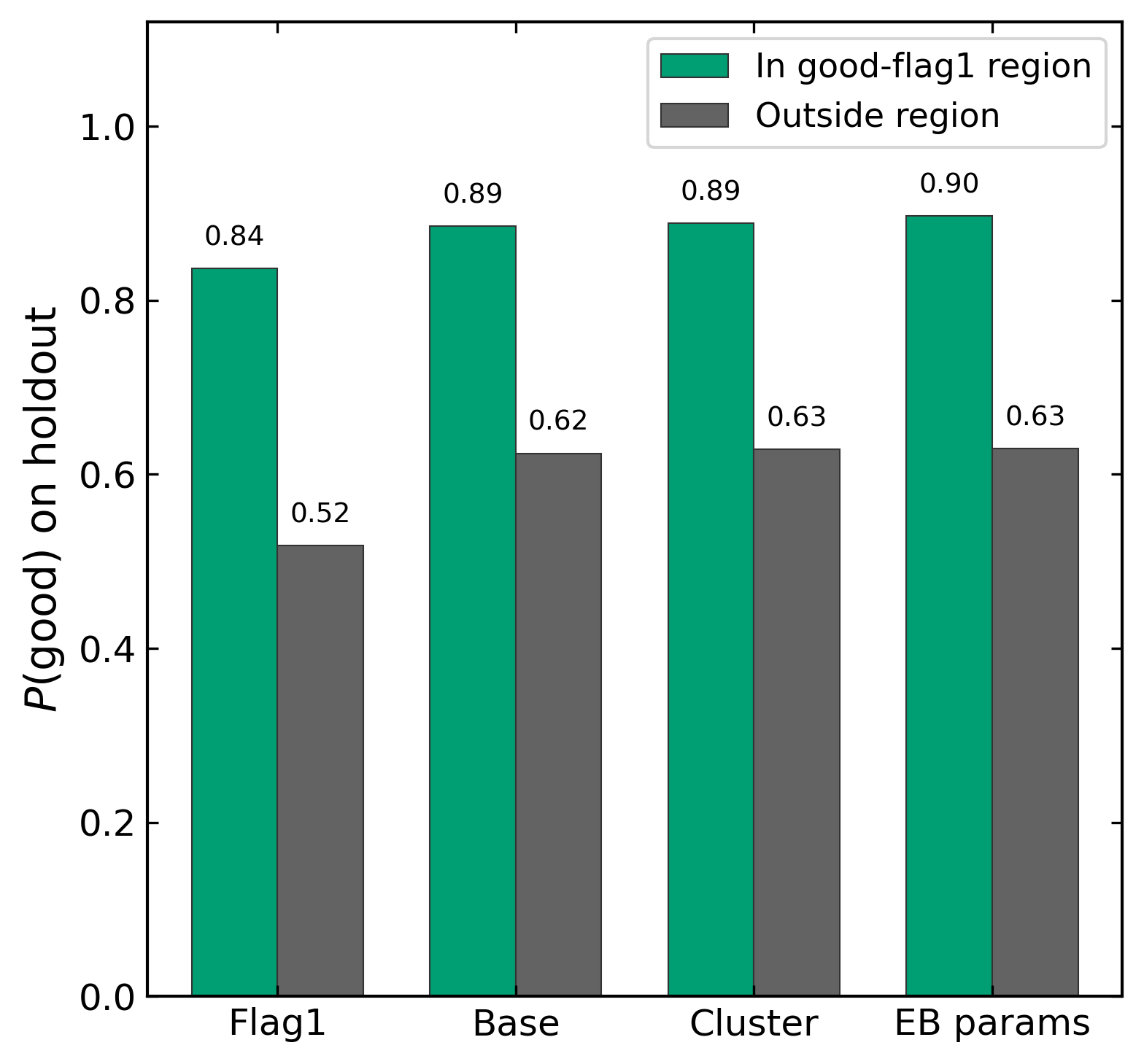}
\caption{Empirical probability of a good prediction ($\delta_i \le 0.10$) on the held-out partition ($N_{\mathrm{hold}} = 8\,476$) for targets falling inside (green) versus outside (grey) the calibration defined good $\mathrm{flag}=1$ PCA region.}
\label{fig:pca_flag1_bars}
\end{figure}

Figure~\ref{fig:pca_flag1_contours} compares the PC1--PC2 KDE contours of good $\mathrm{flag}=1$ predictions against bad $\mathrm{flag}=0$ and bad $\mathrm{flag}=1$ predictions across the four models, confirming that the $80\%$ $\mathrm{flag}=0$ count share in $\mathcal{C}$ does not shift the high probability region onto the failure population. Figure~\ref{fig:pca_flag1_bars} shows the corresponding empirical probability of a good prediction ($\delta_i \le 0.10$) on the held-out $30\%$ partition ($N_{\mathrm{hold}} = 8\,476$) for objects inside versus outside the calibration defined good $\mathrm{flag}=1$ PCA contour.

\end{document}